\documentclass[sigconf,nonacm,screen]{acmart}
\usepackage{booktabs,array}
\definecolor{tcink}{HTML}{182F42}
\definecolor{tche}{HTML}{00796C}
\definecolor{tchc}{HTML}{B04D20}
\expandafter\def\csname valueacAutoB\endcsname{8}
\expandafter\def\csname valueacAutoC\endcsname{0}
\expandafter\def\csname valueacAutoCm\endcsname{1033.45}
\expandafter\def\csname valueacAutoE\endcsname{2,112}
\expandafter\def\csname valueacAutoEm\endcsname{111.89}
\expandafter\def\csname valueacAutoH\endcsname{2,176}
\expandafter\def\csname valueacAutoN\endcsname{24}
\expandafter\def\csname valueacAutoRatio\endcsname{16.43}
\expandafter\def\csname valueacAutoReps\endcsname{3}
\expandafter\def\csname valueacAutoSave\endcsname{89.17}
\expandafter\def\csname valueacAutoSteps\endcsname{8}
\expandafter\def\csname valueacBatches\endcsname{1,455}
\expandafter\def\csname valueacBlock\endcsname{16}
\expandafter\def\csname valueacChatB\endcsname{8}
\expandafter\def\csname valueacChatC\endcsname{114}
\expandafter\def\csname valueacChatCm\endcsname{3013.88}
\expandafter\def\csname valueacChatDelta\endcsname{1260.12}
\expandafter\def\csname valueacChatE\endcsname{272}
\expandafter\def\csname valueacChatEm\endcsname{1753.76}
\expandafter\def\csname valueacChatH\endcsname{275}
\expandafter\def\csname valueacChatN\endcsname{8}
\expandafter\def\csname valueacChatRatio\endcsname{1.72}
\expandafter\def\csname valueacChatReps\endcsname{1}
\expandafter\def\csname valueacChatSave\endcsname{41.81}
\expandafter\def\csname valueacColdB\endcsname{1}
\expandafter\def\csname valueacColdC\endcsname{0}
\expandafter\def\csname valueacColdCm\endcsname{1965.98}
\expandafter\def\csname valueacColdE\endcsname{0}
\expandafter\def\csname valueacColdEm\endcsname{1970.37}
\expandafter\def\csname valueacColdH\endcsname{224}
\expandafter\def\csname valueacColdN\endcsname{3}
\expandafter\def\csname valueacColdRatio\endcsname{1.00}
\expandafter\def\csname valueacColdReps\endcsname{1}
\expandafter\def\csname valueacColdSave\endcsname{-0.22}
\expandafter\def\csname valueacConditions\endcsname{4}
\expandafter\def\csname valueacCoverC\endcsname{41.45}
\expandafter\def\csname valueacCoverE\endcsname{98.91}
\expandafter\def\csname valueacDefaultPairs\endcsname{432}
\expandafter\def\csname valueacDepth\endcsname{48}
\expandafter\def\csname valueacDirectB\endcsname{8}
\expandafter\def\csname valueacDirectC\endcsname{72}
\expandafter\def\csname valueacDirectCm\endcsname{2918.52}
\expandafter\def\csname valueacDirectE\endcsname{208}
\expandafter\def\csname valueacDirectEm\endcsname{2196.12}
\expandafter\def\csname valueacDirectH\endcsname{224}
\expandafter\def\csname valueacDirectN\endcsname{8}
\expandafter\def\csname valueacDirectRatio\endcsname{1.33}
\expandafter\def\csname valueacDirectReps\endcsname{1}
\expandafter\def\csname valueacDirectSave\endcsname{24.75}
\expandafter\def\csname valueacEarlyB\endcsname{1}
\expandafter\def\csname valueacEarlyC\endcsname{60}
\expandafter\def\csname valueacEarlyCm\endcsname{3548.29}
\expandafter\def\csname valueacEarlyE\endcsname{2,048}
\expandafter\def\csname valueacEarlyEm\endcsname{744.92}
\expandafter\def\csname valueacEarlyH\endcsname{2,048}
\expandafter\def\csname valueacEarlyN\endcsname{4}
\expandafter\def\csname valueacEarlyRatio\endcsname{4.76}
\expandafter\def\csname valueacEarlyReps\endcsname{1}
\expandafter\def\csname valueacEarlySave\endcsname{79.01}
\expandafter\def\csname valueacFineRB\endcsname{8}
\expandafter\def\csname valueacFineRC\endcsname{16}
\expandafter\def\csname valueacFineRCm\endcsname{217.65}
\expandafter\def\csname valueacFineRE\endcsname{256}
\expandafter\def\csname valueacFineREm\endcsname{84.33}
\expandafter\def\csname valueacFineRH\endcsname{296}
\expandafter\def\csname valueacFineRN\endcsname{48}
\expandafter\def\csname valueacFineRRatio\endcsname{2.58}
\expandafter\def\csname valueacFineRReps\endcsname{3}
\expandafter\def\csname valueacFineRSave\endcsname{61.26}
\expandafter\def\csname valueacFineTB\endcsname{1}
\expandafter\def\csname valueacFineTC\endcsname{0}
\expandafter\def\csname valueacFineTCm\endcsname{992.05}
\expandafter\def\csname valueacFineTE\endcsname{256}
\expandafter\def\csname valueacFineTEm\endcsname{610.91}
\expandafter\def\csname valueacFineTH\endcsname{302}
\expandafter\def\csname valueacFineTN\endcsname{8}
\expandafter\def\csname valueacFineTRatio\endcsname{1.62}
\expandafter\def\csname valueacFineTReps\endcsname{1}
\expandafter\def\csname valueacFineTSave\endcsname{38.42}
\expandafter\def\csname valueacFirstDiff\endcsname{6}
\expandafter\def\csname valueacFullB\endcsname{8}
\expandafter\def\csname valueacFullC\endcsname{72}
\expandafter\def\csname valueacFullCm\endcsname{2907.88}
\expandafter\def\csname valueacFullE\endcsname{224}
\expandafter\def\csname valueacFullEm\endcsname{1280.99}
\expandafter\def\csname valueacFullH\endcsname{224}
\expandafter\def\csname valueacFullN\endcsname{24}
\expandafter\def\csname valueacFullRatio\endcsname{2.27}
\expandafter\def\csname valueacFullReps\endcsname{3}
\expandafter\def\csname valueacFullSave\endcsname{55.95}
\expandafter\def\csname valueacGen\endcsname{192}
\expandafter\def\csname valueacHcG\endcsname{41.99}
\expandafter\def\csname valueacHeG\endcsname{10.44}
\expandafter\def\csname valueacHistDelta\endcsname{158}
\expandafter\def\csname valueacKVDefault\endcsname{3,072}
\expandafter\def\csname valueacKVWide\endcsname{2,560}
\expandafter\def\csname valueacLateB\endcsname{1}
\expandafter\def\csname valueacLateC\endcsname{1,884}
\expandafter\def\csname valueacLateCm\endcsname{1832.89}
\expandafter\def\csname valueacLateE\endcsname{2,048}
\expandafter\def\csname valueacLateEm\endcsname{731.49}
\expandafter\def\csname valueacLateH\endcsname{2,048}
\expandafter\def\csname valueacLateN\endcsname{4}
\expandafter\def\csname valueacLateRatio\endcsname{2.51}
\expandafter\def\csname valueacLateReps\endcsname{1}
\expandafter\def\csname valueacLateSave\endcsname{60.09}
\expandafter\def\csname valueacLayers\endcsname{20}
\expandafter\def\csname valueacLimited\endcsname{15}
\expandafter\def\csname valueacLiveArchDiff\endcsname{16}
\expandafter\def\csname valueacLiveFine\endcsname{12}
\expandafter\def\csname valueacLiveHits\endcsname{3}
\expandafter\def\csname valueacLiveN\endcsname{16}
\expandafter\def\csname valueacLiveStep\endcsname{193}
\expandafter\def\csname valueacLowShortB\endcsname{1}
\expandafter\def\csname valueacLowShortC\endcsname{0}
\expandafter\def\csname valueacLowShortCm\endcsname{990.75}
\expandafter\def\csname valueacLowShortE\endcsname{0}
\expandafter\def\csname valueacLowShortEm\endcsname{1000.36}
\expandafter\def\csname valueacLowShortH\endcsname{302}
\expandafter\def\csname valueacLowShortN\endcsname{8}
\expandafter\def\csname valueacLowShortRatio\endcsname{0.99}
\expandafter\def\csname valueacLowShortReps\endcsname{1}
\expandafter\def\csname valueacLowShortSave\endcsname{-0.97}
\expandafter\def\csname valueacManager\endcsname{10}
\expandafter\def\csname valueacMatrices\endcsname{80}
\expandafter\def\csname valueacOff\endcsname{50.28}
\expandafter\def\csname valueacOffBig\endcsname{221.92}
\expandafter\def\csname valueacOffPairs\endcsname{254}
\expandafter\def\csname valueacOn\endcsname{51.47}
\expandafter\def\csname valueacOnBig\endcsname{238.56}
\expandafter\def\csname valueacOwnB\endcsname{8}
\expandafter\def\csname valueacOwnC\endcsname{272}
\expandafter\def\csname valueacOwnCm\endcsname{1781.06}
\expandafter\def\csname valueacOwnE\endcsname{272}
\expandafter\def\csname valueacOwnEm\endcsname{1755.49}
\expandafter\def\csname valueacOwnH\endcsname{275}
\expandafter\def\csname valueacOwnN\endcsname{8}
\expandafter\def\csname valueacOwnRatio\endcsname{1.01}
\expandafter\def\csname valueacOwnReps\endcsname{1}
\expandafter\def\csname valueacOwnSave\endcsname{1.44}
\expandafter\def\csname valueacPageB\endcsname{1}
\expandafter\def\csname valueacPageC\endcsname{0}
\expandafter\def\csname valueacPageCm\endcsname{215.49}
\expandafter\def\csname valueacPageE\endcsname{2,112}
\expandafter\def\csname valueacPageEm\endcsname{49.47}
\expandafter\def\csname valueacPageH\endcsname{2,112}
\expandafter\def\csname valueacPageN\endcsname{16}
\expandafter\def\csname valueacPageRatio\endcsname{4.35}
\expandafter\def\csname valueacPageReps\endcsname{2}
\expandafter\def\csname valueacPageSave\endcsname{77.04}
\expandafter\def\csname valueacPhys\endcsname{2,112}
\expandafter\def\csname valueacPrompt\endcsname{83}
\expandafter\def\csname valueacQColdCm\endcsname{222.05}
\expandafter\def\csname valueacQColdEm\endcsname{219.04}
\expandafter\def\csname valueacQLocal\endcsname{2,112}
\expandafter\def\csname valueacQLocalMs\endcsname{50.12}
\expandafter\def\csname valueacQPoolMs\endcsname{227.52}
\expandafter\def\csname valueacQuery\endcsname{26}
\expandafter\def\csname valueacRaised\endcsname{17,920}
\expandafter\def\csname valueacResident\endcsname{48}
\expandafter\def\csname valueacRouted\endcsname{30}
\expandafter\def\csname valueacRows\endcsname{2,994}
\expandafter\def\csname valueacSched\endcsname{4,096}
\expandafter\def\csname valueacShortB\endcsname{1}
\expandafter\def\csname valueacShortC\endcsname{0}
\expandafter\def\csname valueacShortCm\endcsname{51.38}
\expandafter\def\csname valueacShortE\endcsname{0}
\expandafter\def\csname valueacShortEm\endcsname{51.47}
\expandafter\def\csname valueacShortH\endcsname{293.5}
\expandafter\def\csname valueacShortHi\endcsname{320}
\expandafter\def\csname valueacShortLo\endcsname{272}
\expandafter\def\csname valueacShortN\endcsname{96}
\expandafter\def\csname valueacShortRatio\endcsname{1.00}
\expandafter\def\csname valueacShortReps\endcsname{3}
\expandafter\def\csname valueacShortSave\endcsname{-0.19}
\expandafter\def\csname valueacSwitch\endcsname{+2.37}
\expandafter\def\csname valueacSwitchB\endcsname{1}
\expandafter\def\csname valueacSwitchBig\endcsname{+7.50}
\expandafter\def\csname valueacSwitchBigB\endcsname{8}
\expandafter\def\csname valueacTP\endcsname{1}
\expandafter\def\csname valueacTightB\endcsname{1}
\expandafter\def\csname valueacTightC\endcsname{0}
\expandafter\def\csname valueacTightCm\endcsname{2571.88}
\expandafter\def\csname valueacTightE\endcsname{2,112}
\expandafter\def\csname valueacTightEm\endcsname{633.04}
\expandafter\def\csname valueacTightH\endcsname{2,176}
\expandafter\def\csname valueacTightN\endcsname{4}
\expandafter\def\csname valueacTightRatio\endcsname{4.06}
\expandafter\def\csname valueacTightReps\endcsname{1}
\expandafter\def\csname valueacTightSave\endcsname{75.39}
\expandafter\def\csname valueacTightSteps\endcsname{3}
\expandafter\def\csname valueacTightStepsE\endcsname{1}
\expandafter\def\csname valueacTotal\endcsname{32}
\expandafter\def\csname valueacUnit\endcsname{64}
\expandafter\def\csname valueacUva\endcsname{22.5}
\expandafter\def\csname valueacVisible\endcsname{32}
\expandafter\def\csname valueacWarm\endcsname{98}
\expandafter\def\csname valueacWideB\endcsname{8}
\expandafter\def\csname valueacWideC\endcsname{0}
\expandafter\def\csname valueacWideCm\endcsname{1662.63}
\expandafter\def\csname valueacWideE\endcsname{2,112}
\expandafter\def\csname valueacWideEm\endcsname{108.82}
\expandafter\def\csname valueacWideH\endcsname{2,176}
\expandafter\def\csname valueacWideN\endcsname{24}
\expandafter\def\csname valueacWideRatio\endcsname{15.27}
\expandafter\def\csname valueacWideReps\endcsname{3}
\expandafter\def\csname valueacWideRowsC\endcsname{17,629}
\expandafter\def\csname valueacWideRowsE\endcsname{733}
\expandafter\def\csname valueacWideSave\endcsname{93.45}
\expandafter\def\csname valueacWideSteps\endcsname{1}
\expandafter\def\csname valueacZeroB\endcsname{1}
\expandafter\def\csname valueacZeroC\endcsname{0}
\expandafter\def\csname valueacZeroCm\endcsname{207.00}
\expandafter\def\csname valueacZeroE\endcsname{0}
\expandafter\def\csname valueacZeroEm\endcsname{207.64}
\expandafter\def\csname valueacZeroH\endcsname{2,048}
\expandafter\def\csname valueacZeroN\endcsname{16}
\expandafter\def\csname valueacZeroRatio\endcsname{1.00}
\expandafter\def\csname valueacZeroReps\endcsname{2}
\expandafter\def\csname valueacZeroSave\endcsname{-0.31}
\expandafter\def\csname valueaccrange\endcsname{60}
\expandafter\def\csname valueacterr\endcsname{2,126,185}
\expandafter\def\csname valueactivepositions\endcsname{2,438}
\expandafter\def\csname valueactn\endcsname{8,388,608}
\expandafter\def\csname valueada\endcsname{89}
\expandafter\def\csname valueams\endcsname{102.75}
\expandafter\def\csname valueapFail\endcsname{3}
\expandafter\def\csname valueapFree\endcsname{0}
\expandafter\def\csname valueapPass\endcsname{17}
\expandafter\def\csname valueapSamples\endcsname{57,131}
\expandafter\def\csname valueapStarts\endcsname{20}
\expandafter\def\csname valueapUsed\endcsname{0}
\expandafter\def\csname valueawarecpu\endcsname{2.23}
\expandafter\def\csname valueawaretp\endcsname{364}
\expandafter\def\csname valueawarett\endcsname{0.88}
\expandafter\def\csname valuebadpositions\endcsname{0}
\expandafter\def\csname valuebase3\endcsname{0.35}
\expandafter\def\csname valuebase4\endcsname{1.50}
\expandafter\def\csname valuebf23hot\endcsname{1886}
\expandafter\def\csname valuebf23nt\endcsname{14}
\expandafter\def\csname valuebf23steps\endcsname{64}
\expandafter\def\csname valuebf32hot\endcsname{2894}
\expandafter\def\csname valuebf32nt\endcsname{14}
\expandafter\def\csname valuebf32steps\endcsname{64}
\expandafter\def\csname valuebfbig\endcsname{32}
\expandafter\def\csname valuebfbudget\endcsname{23}
\expandafter\def\csname valuebfdepth\endcsname{48}
\expandafter\def\csname valuebfdual\endcsname{108}
\expandafter\def\csname valuebfexperts\endcsname{128}
\expandafter\def\csname valuebffree\endcsname{-2.3}
\expandafter\def\csname valuebfgib\endcsname{54}
\expandafter\def\csname valuebfhi\endcsname{2.262}
\expandafter\def\csname valuebfhold\endcsname{253,952}
\expandafter\def\csname valuebflo\endcsname{2.255}
\expandafter\def\csname valuebfmatched\endcsname{576}
\expandafter\def\csname valuebfmib\endcsname{9}
\expandafter\def\csname valuebfmid\endcsname{768}
\expandafter\def\csname valuebfpaired\endcsname{-1.2}
\expandafter\def\csname valuebfratio\endcsname{2.258}
\expandafter\def\csname valuebfreg\endcsname{34.34375}
\expandafter\def\csname valuebfsave\endcsname{50.5}
\expandafter\def\csname valuebftotal\endcsname{1040}
\expandafter\def\csname valuebfvocab\endcsname{152,064}
\expandafter\def\csname valuebg\endcsname{8}
\expandafter\def\csname valueblasall\endcsname{28}
\expandafter\def\csname valueblasbad\endcsname{11}
\expandafter\def\csname valueblock\endcsname{128}
\expandafter\def\csname valuebsmax\endcsname{12.80}
\expandafter\def\csname valuebsmin\endcsname{1.14}
\expandafter\def\csname valueburst3\endcsname{2.176}
\expandafter\def\csname valueburst4\endcsname{1.782}
\expandafter\def\csname valuecellcount\endcsname{25}
\expandafter\def\csname valueclamp\endcsname{4}
\expandafter\def\csname valuecohort3\endcsname{1.65}
\expandafter\def\csname valuecohort4\endcsname{1.25}
\expandafter\def\csname valuecores\endcsname{8}
\expandafter\def\csname valuecpureuse\endcsname{83.88}
\expandafter\def\csname valuecpurows\endcsname{1,404,988}
\expandafter\def\csname valuecpuwire0\endcsname{45.9}
\expandafter\def\csname valuecpuwire1\endcsname{6.3}
\expandafter\def\csname valuecpuwire2\endcsname{102.4}
\expandafter\def\csname valuecpuwire3\endcsname{140.6}
\expandafter\def\csname valuecpuwire4\endcsname{15.7}
\expandafter\def\csname valuecross3\endcsname{1}
\expandafter\def\csname valuecross4\endcsname{17}
\expandafter\def\csname valuedecay\endcsname{0.92}
\expandafter\def\csname valuededup\endcsname{64}
\expandafter\def\csname valuedivcalls\endcsname{5,554}
\expandafter\def\csname valuedivcpu\endcsname{7,954,060}
\expandafter\def\csname valuedivdiff\endcsname{234}
\expandafter\def\csname valuedivdown\endcsname{2}
\expandafter\def\csname valuedivflips\endcsname{7}
\expandafter\def\csname valuedivhot\endcsname{1,214}
\expandafter\def\csname valuedivmatch\endcsname{196}
\expandafter\def\csname valuedivn\endcsname{364}
\expandafter\def\csname valuedivpct\endcsname{1.92}
\expandafter\def\csname valuedivpre\endcsname{197}
\expandafter\def\csname valuedivtokens\endcsname{38,442}
\expandafter\def\csname valuedivtrunc\endcsname{3}
\expandafter\def\csname valuedivup\endcsname{5}
\expandafter\def\csname valuedivx\endcsname{4}
\expandafter\def\csname valuedivzero\endcsname{0}
\expandafter\def\csname valuedmaus\endcsname{18}
\expandafter\def\csname valuedyncpu\endcsname{0.41}
\expandafter\def\csname valuedynpositions\endcsname{3,200}
\expandafter\def\csname valuedyntp\endcsname{761}
\expandafter\def\csname valuedyntt\endcsname{4.36}
\expandafter\def\csname valueebAdj\endcsname{22.1}
\expandafter\def\csname valueebD\endcsname{82.48}
\expandafter\def\csname valueebRaw\endcsname{31.5}
\expandafter\def\csname valueebT\endcsname{56.54}
\expandafter\def\csname valueedgekernel\endcsname{3.94}
\expandafter\def\csname valueedgent\endcsname{8}
\expandafter\def\csname valueedgespeed\endcsname{1.96}
\expandafter\def\csname valueefAdj\endcsname{14.9}
\expandafter\def\csname valueefD\endcsname{40.74}
\expandafter\def\csname valueefRaw\endcsname{24.2}
\expandafter\def\csname valueefT\endcsname{30.88}
\expandafter\def\csname valueehiAdj\endcsname{11.5}
\expandafter\def\csname valueehiBase\endcsname{708.7}
\expandafter\def\csname valueehiD\endcsname{264.50}
\expandafter\def\csname valueehiLoad\endcsname{0.70}
\expandafter\def\csname valueehiRatio\endcsname{4.28}
\expandafter\def\csname valueehiRaw\endcsname{7.1}
\expandafter\def\csname valueehiT\endcsname{283.20}
\expandafter\def\csname valueehiTime\endcsname{165.7}
\expandafter\def\csname valueeligible\endcsname{143,474}
\expandafter\def\csname valueeloAdj\endcsname{5.3}
\expandafter\def\csname valueeloBase\endcsname{338.7}
\expandafter\def\csname valueeloD\endcsname{425.63}
\expandafter\def\csname valueeloLoad\endcsname{0.35}
\expandafter\def\csname valueeloRatio\endcsname{2.40}
\expandafter\def\csname valueeloRaw\endcsname{3.1}
\expandafter\def\csname valueeloT\endcsname{438.72}
\expandafter\def\csname valueeloTime\endcsname{141.3}
\expandafter\def\csname valueembed\endcsname{2048}
\expandafter\def\csname valueentries\endcsname{65,536}
\expandafter\def\csname valueenvpost\endcsname{53.51}
\expandafter\def\csname valueenvpre\endcsname{43.66}
\expandafter\def\csname valueenvruns\endcsname{14}
\expandafter\def\csname valueenvsec\endcsname{60}
\expandafter\def\csname valueeqAdj\endcsname{10.6}
\expandafter\def\csname valueeqBase\endcsname{422.8}
\expandafter\def\csname valueeqD\endcsname{140.65}
\expandafter\def\csname valueeqLoad\endcsname{1.50}
\expandafter\def\csname valueeqRatio\endcsname{2.83}
\expandafter\def\csname valueeqRaw\endcsname{6.6}
\expandafter\def\csname valueeqT\endcsname{150.00}
\expandafter\def\csname valueeqTime\endcsname{149.2}
\expandafter\def\csname valueerr\endcsname{0.000000}
\expandafter\def\csname valueexout\endcsname{4,227,072}
\expandafter\def\csname valueextra\endcsname{0}
\expandafter\def\csname valuefail\endcsname{1}
\expandafter\def\csname valuefaster\endcsname{3}
\expandafter\def\csname valuefg\endcsname{16}
\expandafter\def\csname valuefirstmiss\endcsname{7,315}
\expandafter\def\csname valuefloor\endcsname{90}
\expandafter\def\csname valuefour\endcsname{4}
\expandafter\def\csname valuefp15hot\endcsname{1470}
\expandafter\def\csname valuefp15nt\endcsname{14}
\expandafter\def\csname valuefp15steps\endcsname{128}
\expandafter\def\csname valuefp23hot\endcsname{4198}
\expandafter\def\csname valuefp23nt\endcsname{14}
\expandafter\def\csname valuefp23steps\endcsname{128}
\expandafter\def\csname valuefpbig\endcsname{23}
\expandafter\def\csname valuefpbudget\endcsname{15}
\expandafter\def\csname valuefpdepth\endcsname{40}
\expandafter\def\csname valuefpdual\endcsname{60}
\expandafter\def\csname valuefpexperts\endcsname{256}
\expandafter\def\csname valuefpfrac\endcsname{13}
\expandafter\def\csname valuefpgib\endcsname{30}
\expandafter\def\csname valuefphi\endcsname{2.012}
\expandafter\def\csname valuefplo\endcsname{1.969}
\expandafter\def\csname valuefpmib\endcsname{3}
\expandafter\def\csname valuefpmid\endcsname{512}
\expandafter\def\csname valuefpratio\endcsname{2.005}
\expandafter\def\csname valuefpsave\endcsname{49.8}
\expandafter\def\csname valuefpvocab\endcsname{248,320}
\expandafter\def\csname valuefrac\endcsname{24}
\expandafter\def\csname valuefxLB\endcsname{1}
\expandafter\def\csname valuefxLBB\endcsname{8}
\expandafter\def\csname valuefxLBFused\endcsname{1421.48}
\expandafter\def\csname valuefxLBGiB\endcsname{15}
\expandafter\def\csname valuefxLBHit\endcsname{724.67}
\expandafter\def\csname valuefxLBPct\endcsname{49.0}
\expandafter\def\csname valuefxLBRatio\endcsname{1.96}
\expandafter\def\csname valuefxLBRep\endcsname{1}
\expandafter\def\csname valuefxLBRowsC\endcsname{1546.00}
\expandafter\def\csname valuefxLBRowsE\endcsname{218.00}
\expandafter\def\csname valuefxLBSaved\endcsname{696.81}
\expandafter\def\csname valuefxLBUnits\endcsname{4}
\expandafter\def\csname valuefxLBytes\endcsname{4.085}
\expandafter\def\csname valuefxLDelta\endcsname{251.72}
\expandafter\def\csname valuefxLFirst\endcsname{4}
\expandafter\def\csname valuefxLFused\endcsname{826.36}
\expandafter\def\csname valuefxLFusedG\endcsname{13.719}
\expandafter\def\csname valuefxLGiB\endcsname{15}
\expandafter\def\csname valuefxLHit\endcsname{376.55}
\expandafter\def\csname valuefxLPct\endcsname{54.4}
\expandafter\def\csname valuefxLRatio\endcsname{2.19}
\expandafter\def\csname valuefxLRep\endcsname{2}
\expandafter\def\csname valuefxLRowsC\endcsname{193.25}
\expandafter\def\csname valuefxLRowsE\endcsname{27.25}
\expandafter\def\csname valuefxLSaved\endcsname{449.81}
\expandafter\def\csname valuefxLSplit\endcsname{1078.08}
\expandafter\def\csname valuefxLSplitG\endcsname{17.804}
\expandafter\def\csname valuefxLUnits\endcsname{32}
\expandafter\def\csname valuefxRB\endcsname{1}
\expandafter\def\csname valuefxRBB\endcsname{8}
\expandafter\def\csname valuefxRBFused\endcsname{121.52}
\expandafter\def\csname valuefxRBGiB\endcsname{48}
\expandafter\def\csname valuefxRBHit\endcsname{49.62}
\expandafter\def\csname valuefxRBPct\endcsname{59.2}
\expandafter\def\csname valuefxRBRatio\endcsname{2.45}
\expandafter\def\csname valuefxRBRep\endcsname{3}
\expandafter\def\csname valuefxRBRowsC\endcsname{1546.00}
\expandafter\def\csname valuefxRBRowsE\endcsname{218.00}
\expandafter\def\csname valuefxRBSaved\endcsname{71.90}
\expandafter\def\csname valuefxRBUnits\endcsname{4}
\expandafter\def\csname valuefxRBytes\endcsname{0.000}
\expandafter\def\csname valuefxRDelta\endcsname{46.94}
\expandafter\def\csname valuefxRFirst\endcsname{4}
\expandafter\def\csname valuefxRFused\endcsname{48.97}
\expandafter\def\csname valuefxRFusedG\endcsname{0.000}
\expandafter\def\csname valuefxRGiB\endcsname{48}
\expandafter\def\csname valuefxRHit\endcsname{48.53}
\expandafter\def\csname valuefxRPct\endcsname{0.9}
\expandafter\def\csname valuefxRRatio\endcsname{1.01}
\expandafter\def\csname valuefxRRep\endcsname{3}
\expandafter\def\csname valuefxRRowsC\endcsname{193.25}
\expandafter\def\csname valuefxRRowsE\endcsname{27.25}
\expandafter\def\csname valuefxRSaved\endcsname{0.45}
\expandafter\def\csname valuefxRSplit\endcsname{95.92}
\expandafter\def\csname valuefxRSplitG\endcsname{0.000}
\expandafter\def\csname valuefxRUnits\endcsname{32}
\expandafter\def\csname valuefxTasks\endcsname{32}
\expandafter\def\csname valuefxTrials\endcsname{620}
\expandafter\def\csname valueg3\endcsname{3.43}
\expandafter\def\csname valueg4\endcsname{3.00}
\expandafter\def\csname valuega3\endcsname{3.37}
\expandafter\def\csname valuega4\endcsname{2.82}
\expandafter\def\csname valuegatebound\endcsname{80}
\expandafter\def\csname valuegatems\endcsname{33.17}
\expandafter\def\csname valuegms\endcsname{102.82}
\expandafter\def\csname valuegscap\endcsname{512}
\expandafter\def\csname valuegsconv\endcsname{197}
\expandafter\def\csname valuegscorrect\endcsname{196}
\expandafter\def\csname valuegsd\endcsname{164}
\expandafter\def\csname valuegsn\endcsname{200}
\expandafter\def\csname valuegsp\endcsname{1.000}
\expandafter\def\csname valuegspre\endcsname{148}
\expandafter\def\csname valuegsrate\endcsname{82.00}
\expandafter\def\csname valuegssecond\endcsname{144}
\expandafter\def\csname valuehecap\endcsname{384}
\expandafter\def\csname valueheconv\endcsname{153}
\expandafter\def\csname valuehecorrect\endcsname{151}
\expandafter\def\csname valuehed\endcsname{70}
\expandafter\def\csname valueheld\endcsname{786,432}
\expandafter\def\csname valuehen\endcsname{164}
\expandafter\def\csname valuehep\endcsname{0.625}
\expandafter\def\csname valuehepre\endcsname{49}
\expandafter\def\csname valueherate\endcsname{42.68}
\expandafter\def\csname valuehesecond\endcsname{67}
\expandafter\def\csname valuehf\endcsname{5.27.1}
\expandafter\def\csname valuehit0\endcsname{90.6}
\expandafter\def\csname valuehit1\endcsname{97.3}
\expandafter\def\csname valuehit2\endcsname{51.6}
\expandafter\def\csname valuehit3\endcsname{64.3}
\expandafter\def\csname valuehit4\endcsname{93.3}
\expandafter\def\csname valuehorizon\endcsname{8}
\expandafter\def\csname valuehotus\endcsname{5}
\expandafter\def\csname valueids3\endcsname{515}
\expandafter\def\csname valueids4\endcsname{434}
\expandafter\def\csname valueincrement\endcsname{0.25}
\expandafter\def\csname valueinrange\endcsname{30}
\expandafter\def\csname valuejobs\endcsname{13}
\expandafter\def\csname valuejointcpu\endcsname{1,978}
\expandafter\def\csname valuejointms\endcsname{40.05}
\expandafter\def\csname valuekernel\endcsname{3.35}
\expandafter\def\csname valuektdelta\endcsname{26.750000}
\expandafter\def\csname valuektfirst\endcsname{1.0625}
\expandafter\def\csname valuektfirstgap\endcsname{1.0625}
\expandafter\def\csname valuektfirstmatch\endcsname{16}
\expandafter\def\csname valuektflip\endcsname{3.91}
\expandafter\def\csname valuektmatch\endcsname{123}
\expandafter\def\csname valuektours\endcsname{48.14}
\expandafter\def\csname valuektrequests\endcsname{1}
\expandafter\def\csname valuektspeed\endcsname{2.99}
\expandafter\def\csname valuektstart\endcsname{4}
\expandafter\def\csname valuekttok\endcsname{16.11}
\expandafter\def\csname valuekttotal\endcsname{128}
\expandafter\def\csname valuektversion\endcsname{0.7.2}
\expandafter\def\csname valuekv\endcsname{2,050}
\expandafter\def\csname valuekvAlignC\endcsname{209}
\expandafter\def\csname valuekvAlignE\endcsname{0}
\expandafter\def\csname valuekvBatch\endcsname{16}
\expandafter\def\csname valuekvBatches\endcsname{2}
\expandafter\def\csname valuekvBillions\endcsname{1.526}
\expandafter\def\csname valuekvBlock\endcsname{16}
\expandafter\def\csname valuekvBlocks\endcsname{384}
\expandafter\def\csname valuekvBudget\endcsname{192}
\expandafter\def\csname valuekvBytesPctC\endcsname{0.00}
\expandafter\def\csname valuekvBytesPctE\endcsname{100.00}
\expandafter\def\csname valuekvEarlyC\endcsname{13}
\expandafter\def\csname valuekvEarlyE\endcsname{13}
\expandafter\def\csname valuekvEosBlocks\endcsname{315}
\expandafter\def\csname valuekvEosForkC\endcsname{28}
\expandafter\def\csname valuekvEosForkE\endcsname{0}
\expandafter\def\csname valuekvEosKeptC\endcsname{49}
\expandafter\def\csname valuekvEosKeptE\endcsname{315}
\expandafter\def\csname valuekvForkC\endcsname{32}
\expandafter\def\csname valuekvForkE\endcsname{0}
\expandafter\def\csname valuekvInvalidC\endcsname{5,103}
\expandafter\def\csname valuekvInvalidE\endcsname{0}
\expandafter\def\csname valuekvKeptC\endcsname{52}
\expandafter\def\csname valuekvKeptE\endcsname{384}
\expandafter\def\csname valuekvKeptPctC\endcsname{13.54}
\expandafter\def\csname valuekvKeptPctE\endcsname{100.00}
\expandafter\def\csname valuekvLogits\endcsname{1,525,678,080}
\expandafter\def\csname valuekvLostC\endcsname{332}
\expandafter\def\csname valuekvLostE\endcsname{0}
\expandafter\def\csname valuekvLostPctC\endcsname{86.46}
\expandafter\def\csname valuekvLostPctE\endcsname{0.00}
\expandafter\def\csname valuekvMax\endcsname{0}
\expandafter\def\csname valuekvMeanC\endcsname{682.35}
\expandafter\def\csname valuekvMeanE\endcsname{0.00}
\expandafter\def\csname valuekvMiBBranch\endcsname{110.21}
\expandafter\def\csname valuekvNetPages\endcsname{0.00}
\expandafter\def\csname valuekvP50C\endcsname{689.52}
\expandafter\def\csname valuekvP50E\endcsname{0.00}
\expandafter\def\csname valuekvP95C\endcsname{804.79}
\expandafter\def\csname valuekvP95E\endcsname{0.00}
\expandafter\def\csname valuekvPage\endcsname{2,112}
\expandafter\def\csname valuekvPayload\endcsname{30.80}
\expandafter\def\csname valuekvPromptMatchC\endcsname{0}
\expandafter\def\csname valuekvPromptMatchE\endcsname{32}
\expandafter\def\csname valuekvQueryC\endcsname{248.52}
\expandafter\def\csname valuekvQueryE\endcsname{239.07}
\expandafter\def\csname valuekvRatioC\endcsname{2.75}
\expandafter\def\csname valuekvRatioE\endcsname{0.00}
\expandafter\def\csname valuekvRepeat\endcsname{3}
\expandafter\def\csname valuekvStatePctC\endcsname{0.00}
\expandafter\def\csname valuekvStatePctE\endcsname{100.00}
\expandafter\def\csname valuekvSuffixC\endcsname{5,312}
\expandafter\def\csname valuekvSuffixE\endcsname{0}
\expandafter\def\csname valuekvTasks\endcsname{32}
\expandafter\def\csname valuekvTimings\endcsname{96}
\expandafter\def\csname valuekvTokens\endcsname{6,144}
\expandafter\def\csname valuekvTurns\endcsname{2}
\expandafter\def\csname valuekvVocab\endcsname{248,320}
\expandafter\def\csname valuelanes\endcsname{8}
\expandafter\def\csname valuelaunchus\endcsname{45}
\expandafter\def\csname valueleak\endcsname{0}
\expandafter\def\csname valuelogical\endcsname{16}
\expandafter\def\csname valuelut\endcsname{256}
\expandafter\def\csname valuelvArms\endcsname{3}
\expandafter\def\csname valuelvAttain\endcsname{100}
\expandafter\def\csname valuelvBillion\endcsname{8.173}
\expandafter\def\csname valuelvBudget\endcsname{15}
\expandafter\def\csname valuelvCPass\endcsname{5}
\expandafter\def\csname valuelvCStrict\endcsname{2}
\expandafter\def\csname valuelvCalls\endcsname{94,120}
\expandafter\def\csname valuelvCells\endcsname{9}
\expandafter\def\csname valuelvClean\endcsname{39}
\expandafter\def\csname valuelvComparable\endcsname{2}
\expandafter\def\csname valuelvConv\endcsname{-1.58}
\expandafter\def\csname valuelvConvBig\endcsname{+3.99}
\expandafter\def\csname valuelvConvBigHi\endcsname{+22.56}
\expandafter\def\csname valuelvConvBigLo\endcsname{-0.65}
\expandafter\def\csname valuelvConvHi\endcsname{-0.88}
\expandafter\def\csname valuelvConvLo\endcsname{-3.67}
\expandafter\def\csname valuelvDHi\endcsname{50.0}
\expandafter\def\csname valuelvDLo\endcsname{29.2}
\expandafter\def\csname valuelvDOnlyHi\endcsname{50.0}
\expandafter\def\csname valuelvDOnlyLo\endcsname{33.3}
\expandafter\def\csname valuelvDPass\endcsname{5}
\expandafter\def\csname valuelvDStrict\endcsname{3}
\expandafter\def\csname valuelvEOS\endcsname{308}
\expandafter\def\csname valuelvErr\endcsname{0}
\expandafter\def\csname valuelvEvac\endcsname{0}
\expandafter\def\csname valuelvExact\endcsname{12}
\expandafter\def\csname valuelvFlips\endcsname{8}
\expandafter\def\csname valuelvFloor\endcsname{90}
\expandafter\def\csname valuelvFree\endcsname{0}
\expandafter\def\csname valuelvFront\endcsname{0.980}
\expandafter\def\csname valuelvFrontStrict\endcsname{0.850}
\expandafter\def\csname valuelvHighPass\endcsname{0}
\expandafter\def\csname valuelvHighWindows\endcsname{18}
\expandafter\def\csname valuelvHot\endcsname{4,198}
\expandafter\def\csname valuelvLarge\endcsname{23}
\expandafter\def\csname valuelvLight\endcsname{0.25}
\expandafter\def\csname valuelvLimit\endcsname{4,096}
\expandafter\def\csname valuelvLogits\endcsname{8,173,204,480}
\expandafter\def\csname valuelvMax\endcsname{256}
\expandafter\def\csname valuelvMean\endcsname{114.86}
\expandafter\def\csname valuelvMiddle\endcsname{0.35}
\expandafter\def\csname valuelvMin\endcsname{64}
\expandafter\def\csname valuelvPilots\endcsname{2}
\expandafter\def\csname valuelvPolls\endcsname{156,282}
\expandafter\def\csname valuelvRate\endcsname{0.75}
\expandafter\def\csname valuelvRates\endcsname{3}
\expandafter\def\csname valuelvRequests\endcsname{864}
\expandafter\def\csname valuelvRows\endcsname{32,914}
\expandafter\def\csname valuelvRuns\endcsname{39}
\expandafter\def\csname valuelvSeeds\endcsname{3}
\expandafter\def\csname valuelvShort\endcsname{500}
\expandafter\def\csname valuelvSlots\endcsname{4,456}
\expandafter\def\csname valuelvStrict\endcsname{95}
\expandafter\def\csname valuelvTP\endcsname{-64.91}
\expandafter\def\csname valuelvTPBig\endcsname{-35.60}
\expandafter\def\csname valuelvTPBigHi\endcsname{+1.93}
\expandafter\def\csname valuelvTPBigLo\endcsname{-35.90}
\expandafter\def\csname valuelvTPHi\endcsname{-61.56}
\expandafter\def\csname valuelvTPLo\endcsname{-70.66}
\expandafter\def\csname valuelvTPass\endcsname{5}
\expandafter\def\csname valuelvTStrict\endcsname{2}
\expandafter\def\csname valuelvTT\endcsname{-73.09}
\expandafter\def\csname valuelvTTBig\endcsname{-60.97}
\expandafter\def\csname valuelvTTBigHi\endcsname{-56.32}
\expandafter\def\csname valuelvTTBigLo\endcsname{-61.63}
\expandafter\def\csname valuelvTTHi\endcsname{-64.09}
\expandafter\def\csname valuelvTTLo\endcsname{-93.83}
\expandafter\def\csname valuelvTarget\endcsname{300}
\expandafter\def\csname valuelvTasks\endcsname{24}
\expandafter\def\csname valuelvTok\endcsname{+45.78}
\expandafter\def\csname valuelvTokBig\endcsname{-3.50}
\expandafter\def\csname valuelvTokBigHi\endcsname{-0.13}
\expandafter\def\csname valuelvTokBigLo\endcsname{-4.41}
\expandafter\def\csname valuelvTokHi\endcsname{+62.78}
\expandafter\def\csname valuelvTokLo\endcsname{+43.25}
\expandafter\def\csname valuelvTokens\endcsname{99,237}
\expandafter\def\csname valuelvTtftLimit\endcsname{10}
\expandafter\def\csname valuelvUsed\endcsname{0}
\expandafter\def\csname valuelvWindows\endcsname{36}
\expandafter\def\csname valuemaact\endcsname{1,048,576}
\expandafter\def\csname valuemaallfaults\endcsname{5}
\expandafter\def\csname valuemaarms\endcsname{5}
\expandafter\def\csname valuemabackup\endcsname{0}
\expandafter\def\csname valuemabk\endcsname{64}
\expandafter\def\csname valuemabkbad\endcsname{6}
\expandafter\def\csname valuemabkcalls\endcsname{6}
\expandafter\def\csname valuemabkerr\endcsname{0.0234375}
\expandafter\def\csname valuemabkneq\endcsname{392,190}
\expandafter\def\csname valuemabkraw\endcsname{0.0234375}
\expandafter\def\csname valuemabkref\endcsname{128}
\expandafter\def\csname valuemabktotal\endcsname{786,432}
\expandafter\def\csname valuemabsfixed\endcsname{106.48}
\expandafter\def\csname valuemabsms\endcsname{99.23}
\expandafter\def\csname valuemabsn\endcsname{17}
\expandafter\def\csname valuemabsprefill\endcsname{48}
\expandafter\def\csname valuemabsr\endcsname{94}
\expandafter\def\csname valuemabssteps\endcsname{16}
\expandafter\def\csname valuemabswin\endcsname{6.81}
\expandafter\def\csname valuemabucket0\endcsname{4}
\expandafter\def\csname valuemabucket1\endcsname{8}
\expandafter\def\csname valuemabucket2\endcsname{16}
\expandafter\def\csname valuemabucket3\endcsname{64}
\expandafter\def\csname valuemabucket4\endcsname{2,048}
\expandafter\def\csname valuemabuckets\endcsname{5}
\expandafter\def\csname valuemabytechecks\endcsname{1,542}
\expandafter\def\csname valuemacert\endcsname{62}
\expandafter\def\csname valuemacross\endcsname{84}
\expandafter\def\csname valuemadense\endcsname{480}
\expandafter\def\csname valuemadensebad\endcsname{144}
\expandafter\def\csname valuemadenseok\endcsname{336}
\expandafter\def\csname valuemadown\endcsname{196}
\expandafter\def\csname valuemadownb\endcsname{3.67}
\expandafter\def\csname valuemadowncalls\endcsname{2,669}
\expandafter\def\csname valuemadownflips\endcsname{0}
\expandafter\def\csname valuemadownhist\endcsname{7}
\expandafter\def\csname valuemadownids\endcsname{14,748}
\expandafter\def\csname valuemadownlogits\endcsname{3,667,438,080}
\expandafter\def\csname valuemadownrows\endcsname{14,769}
\expandafter\def\csname valuemaedgeelements\endcsname{7,946,240}
\expandafter\def\csname valuemaedgemid\endcsname{7,679,654}
\expandafter\def\csname valuemaedgepeak\endcsname{1.86328125}
\expandafter\def\csname valuemaedgeper\endcsname{32}
\expandafter\def\csname valuemaedgerows\endcsname{320}
\expandafter\def\csname valuemaedges\endcsname{10}
\expandafter\def\csname valuemaelapsed\endcsname{0.31}
\expandafter\def\csname valuemaelapsedfixed\endcsname{11.282}
\expandafter\def\csname valuemaelapsedtc\endcsname{11.246}
\expandafter\def\csname valuemaexpertg\endcsname{69.6}
\expandafter\def\csname valuemaexpertnew\endcsname{253.6}
\expandafter\def\csname valuemaexpertold\endcsname{835.2}
\expandafter\def\csname valuemaexpertret\endcsname{96.46}
\expandafter\def\csname valuemaexpertsbs\endcsname{49.03}
\expandafter\def\csname valuemafaults\endcsname{4}
\expandafter\def\csname valuemafixedg\endcsname{5.3}
\expandafter\def\csname valuemafixedtp\endcsname{278.2}
\expandafter\def\csname valuemafour\endcsname{4}
\expandafter\def\csname valuemagemv\endcsname{48}
\expandafter\def\csname valuemagemvbad\endcsname{36}
\expandafter\def\csname valuemagpuhi\endcsname{-4.68}
\expandafter\def\csname valuemagpulo\endcsname{-9.56}
\expandafter\def\csname valuemagputp\endcsname{263.5}
\expandafter\def\csname valuemagputpot\endcsname{9.4}
\expandafter\def\csname valuemagpuwhole\endcsname{291.0}
\expandafter\def\csname valuemagroups\endcsname{2}
\expandafter\def\csname valuemagsm\endcsname{32}
\expandafter\def\csname valuemagsmtiles\endcsname{1,659}
\expandafter\def\csname valuemah\endcsname{1,470}
\expandafter\def\csname valuemahe\endcsname{164}
\expandafter\def\csname valuemahetiles\endcsname{20,997}
\expandafter\def\csname valuemahistbad\endcsname{8}
\expandafter\def\csname valuemahistory\endcsname{80}
\expandafter\def\csname valuemahistpass\endcsname{59}
\expandafter\def\csname valuemaidletp\endcsname{273.8}
\expandafter\def\csname valuemaisolated\endcsname{2,926}
\expandafter\def\csname valuemalayer\endcsname{20}
\expandafter\def\csname valuemaleak0\endcsname{0}
\expandafter\def\csname valuemaleak1\endcsname{4}
\expandafter\def\csname valuemaleak2\endcsname{8}
\expandafter\def\csname valuemalogits\endcsname{735,027,200}
\expandafter\def\csname valuemaluttp\endcsname{836.0}
\expandafter\def\csname valuemamatrix\endcsname{50}
\expandafter\def\csname valuemamatrixrows\endcsname{14,800}
\expandafter\def\csname valuemamismatch\endcsname{0}
\expandafter\def\csname valuemamovebs\endcsname{42.43}
\expandafter\def\csname valuemamovedp95\endcsname{210.55}
\expandafter\def\csname valuemamoveon\endcsname{64.63}
\expandafter\def\csname valuemamxcsr\endcsname{0x1f80}
\expandafter\def\csname valuemanativebits\endcsname{0x3d00}
\expandafter\def\csname valuemanhi\endcsname{65}
\expandafter\def\csname valuemanlo\endcsname{63}
\expandafter\def\csname valuemanmid\endcsname{64}
\expandafter\def\csname valuemanone\endcsname{94.53}
\expandafter\def\csname valuemanonep95\endcsname{273.8}
\expandafter\def\csname valuemanonewins\endcsname{2}
\expandafter\def\csname valuemaone\endcsname{1}
\expandafter\def\csname valuemaonlineq\endcsname{4.5}
\expandafter\def\csname valuemaonn\endcsname{70}
\expandafter\def\csname valuemaonr\endcsname{634}
\expandafter\def\csname valuemaops\endcsname{2048}
\expandafter\def\csname valuemaotherbits\endcsname{0x3d01}
\expandafter\def\csname valuemaover\endcsname{0.50}
\expandafter\def\csname valuemaoverhi\endcsname{3.33}
\expandafter\def\csname valuemaoverlo\endcsname{-1.25}
\expandafter\def\csname valuemaoveronline\endcsname{0.82}
\expandafter\def\csname valuemapairs\endcsname{4}
\expandafter\def\csname valuemapeak\endcsname{14.9478}
\expandafter\def\csname valuemapermute\endcsname{6}
\expandafter\def\csname valuemapool\endcsname{1,728}
\expandafter\def\csname valuemaprefetch\endcsname{2}
\expandafter\def\csname valuemapreload\endcsname{23}
\expandafter\def\csname valuemaprotected\endcsname{30}
\expandafter\def\csname valuemaprotectedlogits\endcsname{2,205,081,600}
\expandafter\def\csname valuemarealized\endcsname{3.889}
\expandafter\def\csname valuemarefs\endcsname{21}
\expandafter\def\csname valuemareserve\endcsname{768}
\expandafter\def\csname valuemaretiles\endcsname{7,068}
\expandafter\def\csname valuemarh\endcsname{1,214}
\expandafter\def\csname valuemarows\endcsname{2,960}
\expandafter\def\csname valuemascales\endcsname{8,192}
\expandafter\def\csname valuemaseed\endcsname{12,152,026}
\expandafter\def\csname valuemaslots\endcsname{256}
\expandafter\def\csname valuemasplit\endcsname{108}
\expandafter\def\csname valuemasplitbad\endcsname{108}
\expandafter\def\csname valuemastress\endcsname{43}
\expandafter\def\csname valuemastressfree\endcsname{43}
\expandafter\def\csname valuemastressids\endcsname{256}
\expandafter\def\csname valuematargetchecks\endcsname{794}
\expandafter\def\csname valuematempl\endcsname{4}
\expandafter\def\csname valuemathree\endcsname{3}
\expandafter\def\csname valuematileg\endcsname{54.3}
\expandafter\def\csname valuematilenew\endcsname{280.2}
\expandafter\def\csname valuematileold\endcsname{613.7}
\expandafter\def\csname valuematileret\endcsname{100}
\expandafter\def\csname valuematilesbs\endcsname{19.73}
\expandafter\def\csname valuematwo\endcsname{2}
\expandafter\def\csname valuemaunguarded\endcsname{94.06}
\expandafter\def\csname valuemawarm\endcsname{2430.1}
\expandafter\def\csname valuemawholegpu\endcsname{291.0}
\expandafter\def\csname valuemawindows\endcsname{10}
\expandafter\def\csname valuemawins\endcsname{4}
\expandafter\def\csname valuemawl0\endcsname{108}
\expandafter\def\csname valuemawl1\endcsname{112}
\expandafter\def\csname valuemawl2\endcsname{116}
\expandafter\def\csname valuemaxbs\endcsname{16}
\expandafter\def\csname valuemerged\endcsname{528,384}
\expandafter\def\csname valuemicrok\endcsname{16}
\expandafter\def\csname valuemidbs\endcsname{8}
\expandafter\def\csname valueminexp\endcsname{-90}
\expandafter\def\csname valueminfree\endcsname{47.34}
\expandafter\def\csname valuemissed\endcsname{4,508}
\expandafter\def\csname valuenbatch\endcsname{8}
\expandafter\def\csname valuenethits\endcsname{283}
\expandafter\def\csname valuenewval\endcsname{0.875}
\expandafter\def\csname valuenexternal\endcsname{18}
\expandafter\def\csname valuenq\endcsname{5}
\expandafter\def\csname valuenquant\endcsname{2,097,152}
\expandafter\def\csname valuenr\endcsname{40}
\expandafter\def\csname valuenrChatCPURows\endcsname{350,720}
\expandafter\def\csname valuenrChatHCFork\endcsname{8}
\expandafter\def\csname valuenrChatHCTokens\endcsname{1,070}
\expandafter\def\csname valuenrChatHEBad\endcsname{0}
\expandafter\def\csname valuenrChatHEFork\endcsname{0}
\expandafter\def\csname valuenrChatLogits\endcsname{233,570,304}
\expandafter\def\csname valuenrChatNativeBad\endcsname{0}
\expandafter\def\csname valuenrChatNativeFork\endcsname{0}
\expandafter\def\csname valuenrChatTasks\endcsname{8}
\expandafter\def\csname valuenrOCPURows\endcsname{92,025}
\expandafter\def\csname valuenrOHCFork\endcsname{14}
\expandafter\def\csname valuenrOHCTokens\endcsname{1,990}
\expandafter\def\csname valuenrOHEBad\endcsname{0}
\expandafter\def\csname valuenrOHEFork\endcsname{0}
\expandafter\def\csname valuenrOLogits\endcsname{467,140,608}
\expandafter\def\csname valuenrONativeBad\endcsname{0}
\expandafter\def\csname valuenrONativeFork\endcsname{0}
\expandafter\def\csname valuenrOTasks\endcsname{16}
\expandafter\def\csname valuenrQCPURows\endcsname{679,620}
\expandafter\def\csname valuenrQHCFork\endcsname{32}
\expandafter\def\csname valuenrQHCTokens\endcsname{4,776}
\expandafter\def\csname valuenrQHEBad\endcsname{0}
\expandafter\def\csname valuenrQHEFork\endcsname{0}
\expandafter\def\csname valuenrQLogits\endcsname{1,525,678,080}
\expandafter\def\csname valuenrQNativeBad\endcsname{0}
\expandafter\def\csname valuenrQNativeFork\endcsname{0}
\expandafter\def\csname valuenrQTasks\endcsname{32}
\expandafter\def\csname valuenrRepeats\endcsname{2}
\expandafter\def\csname valuenrTokens\endcsname{192}
\expandafter\def\csname valuenrVCPURows\endcsname{285,440}
\expandafter\def\csname valuenrVHCFork\endcsname{8}
\expandafter\def\csname valuenrVHCTokens\endcsname{1,097}
\expandafter\def\csname valuenrVHEBad\endcsname{0}
\expandafter\def\csname valuenrVHEFork\endcsname{0}
\expandafter\def\csname valuenrVLogits\endcsname{233,570,304}
\expandafter\def\csname valuenrVNativeBad\endcsname{0}
\expandafter\def\csname valuenrVNativeFork\endcsname{0}
\expandafter\def\csname valuenrVTasks\endcsname{8}
\expandafter\def\csname valuenrounds\endcsname{3}
\expandafter\def\csname valuenscale\endcsname{16,384}
\expandafter\def\csname valuenshapes\endcsname{9}
\expandafter\def\csname valueoffload\endcsname{26.00}
\expandafter\def\csname valueoldval\endcsname{0.8751220703125}
\expandafter\def\csname valueomdyn\endcsname{29.12}
\expandafter\def\csname valueone\endcsname{1}
\expandafter\def\csname valueopositions\endcsname{1,600}
\expandafter\def\csname valueoraclehi\endcsname{1.897}
\expandafter\def\csname valueoraclelo\endcsname{1.857}
\expandafter\def\csname valueoraclems\endcsname{203.4}
\expandafter\def\csname valueoracleratio\endcsname{1.892}
\expandafter\def\csname valueoraclesave\endcsname{47.3}
\expandafter\def\csname valueortver\endcsname{0.4.0}
\expandafter\def\csname valueours3\endcsname{1.20}
\expandafter\def\csname valueours4\endcsname{4.50}
\expandafter\def\csname valueoutkib\endcsname{4}
\expandafter\def\csname valuepaAfterWinsbf\endcsname{4}
\expandafter\def\csname valuepaAfterWinsfp\endcsname{1}
\expandafter\def\csname valuepaChecks\endcsname{196}
\expandafter\def\csname valuepaCompbf\endcsname{1.34}
\expandafter\def\csname valuepaCompfp\endcsname{0.38}
\expandafter\def\csname valuepaDbf\endcsname{2.339}
\expandafter\def\csname valuepaDfp\endcsname{2.070}
\expandafter\def\csname valuepaDmsbf\endcsname{467.88}
\expandafter\def\csname valuepaDmsfp\endcsname{215.25}
\expandafter\def\csname valuepaDroundbf\endcsname{2.34}
\expandafter\def\csname valuepaDroundfp\endcsname{2.07}
\expandafter\def\csname valuepaDualFirstbf\endcsname{-0.13}
\expandafter\def\csname valuepaDualFirstfp\endcsname{1.17}
\expandafter\def\csname valuepaDualLastbf\endcsname{-5.06}
\expandafter\def\csname valuepaDualLastfp\endcsname{-3.20}
\expandafter\def\csname valuepaDualmsbf\endcsname{202.67}
\expandafter\def\csname valuepaDualmsfp\endcsname{104.97}
\expandafter\def\csname valuepaEdgeWinsbf\endcsname{5}
\expandafter\def\csname valuepaEdgeWinsfp\endcsname{7}
\expandafter\def\csname valuepaExcluded\endcsname{400}
\expandafter\def\csname valuepaExtra\endcsname{0}
\expandafter\def\csname valuepaFoldbf\endcsname{4}
\expandafter\def\csname valuepaFoldfp\endcsname{5}
\expandafter\def\csname valuepaFreezeDualbf\endcsname{198.47}
\expandafter\def\csname valuepaFreezeDualfp\endcsname{107.09}
\expandafter\def\csname valuepaFreezeHbf\endcsname{212.87}
\expandafter\def\csname valuepaFreezeHfp\endcsname{140.29}
\expandafter\def\csname valuepaFreezeVbf\endcsname{199.38}
\expandafter\def\csname valuepaFreezeVfp\endcsname{101.87}
\expandafter\def\csname valuepaGainbf\endcsname{8.80}
\expandafter\def\csname valuepaGainfp\endcsname{14.03}
\expandafter\def\csname valuepaGapbf\endcsname{-2.60}
\expandafter\def\csname valuepaGapfp\endcsname{-1.01}
\expandafter\def\csname valuepaGateRows\endcsname{144}
\expandafter\def\csname valuepaHair\endcsname{89.9655}
\expandafter\def\csname valuepaHairDual\endcsname{91.1517}
\expandafter\def\csname valuepaHairMin\endcsname{3.500}
\expandafter\def\csname valuepaHairQ\endcsname{4.50}
\expandafter\def\csname valuepaHairRate\endcsname{3.499}
\expandafter\def\csname valuepaHbf\endcsname{2}
\expandafter\def\csname valuepaHeldbf\endcsname{253,952}
\expandafter\def\csname valuepaHeldfp\endcsname{786,432}
\expandafter\def\csname valuepaHfp\endcsname{1}
\expandafter\def\csname valuepaHighD\endcsname{45.33}
\expandafter\def\csname valuepaHighV\endcsname{50.15}
\expandafter\def\csname valuepaHmsbf\endcsname{217.69}
\expandafter\def\csname valuepaHmsfp\endcsname{118.54}
\expandafter\def\csname valuepaHorDbf\endcsname{2.149}
\expandafter\def\csname valuepaHorDfp\endcsname{1.816}
\expandafter\def\csname valuepaLogits\endcsname{8,953,036,800}
\expandafter\def\csname valuepaMicroK\endcsname{16}
\expandafter\def\csname valuepaMidbf\endcsname{0.70}
\expandafter\def\csname valuepaMidfp\endcsname{3.00}
\expandafter\def\csname valuepaMissbf\endcsname{55,414}
\expandafter\def\csname valuepaMissfp\endcsname{148,373}
\expandafter\def\csname valuepaMonebf\endcsname{78.45}
\expandafter\def\csname valuepaMonefp\endcsname{84.56}
\expandafter\def\csname valuepaOver\endcsname{4.376}
\expandafter\def\csname valuepaOwnbf\endcsname{9}
\expandafter\def\csname valuepaOwnfp\endcsname{5}
\expandafter\def\csname valuepaPassbf\endcsname{1.20}
\expandafter\def\csname valuepaPassfp\endcsname{3.00}
\expandafter\def\csname valuepaRAMbf\endcsname{54}
\expandafter\def\csname valuepaRAMfp\endcsname{30}
\expandafter\def\csname valuepaReps\endcsname{9}
\expandafter\def\csname valuepaReverse\endcsname{0.904}
\expandafter\def\csname valuepaRounds\endcsname{2}
\expandafter\def\csname valuepaRows\endcsname{40,768}
\expandafter\def\csname valuepaTiles\endcsname{3}
\expandafter\def\csname valuepaUnfreezebf\endcsname{6.98}
\expandafter\def\csname valuepaUnfreezefp\endcsname{2.17}
\expandafter\def\csname valuepaUnpackbf\endcsname{28.86}
\expandafter\def\csname valuepaUnpackfp\endcsname{9.31}
\expandafter\def\csname valuepaVbf\endcsname{8}
\expandafter\def\csname valuepaVfp\endcsname{5}
\expandafter\def\csname valuepaVmsbf\endcsname{200.08}
\expandafter\def\csname valuepaVmsfp\endcsname{103.96}
\expandafter\def\csname valuepaWcol\endcsname{88}
\expandafter\def\csname valuepaWden\endcsname{65536}
\expandafter\def\csname valuepaWexact\endcsname{2057}
\expandafter\def\csname valuepaWgpu\endcsname{0x3d00}
\expandafter\def\csname valuepaWindows\endcsname{48}
\expandafter\def\csname valuepaWint\endcsname{0x3d01}
\expandafter\def\csname valuepaWitness\endcsname{0.875}
\expandafter\def\csname valuepaWnative\endcsname{2056}
\expandafter\def\csname valuepaWorkers\endcsname{14}
\expandafter\def\csname valuepaWrow\endcsname{233}
\expandafter\def\csname valuepaWwbig\endcsname{16}
\expandafter\def\csname valuepaWwden\endcsname{128}
\expandafter\def\csname valuepaWxbig\endcsname{9}
\expandafter\def\csname valuepaWxden\endcsname{512}
\expandafter\def\csname valuepaWxsmall\endcsname{1}
\expandafter\def\csname valuepackageid\endcsname{0}
\expandafter\def\csname valuepbAdmission\endcsname{103.08}
\expandafter\def\csname valuepbApex\endcsname{109.16}
\expandafter\def\csname valuepbApexRegret\endcsname{0.173}
\expandafter\def\csname valuepbAuditLayers\endcsname{315,440}
\expandafter\def\csname valuepbB\endcsname{3}
\expandafter\def\csname valuepbB3Seed\endcsname{12152026}
\expandafter\def\csname valuepbCalls\endcsname{759}
\expandafter\def\csname valuepbCells\endcsname{9}
\expandafter\def\csname valuepbChoices\endcsname{398}
\expandafter\def\csname valuepbControlledDelta\endcsname{0.9375}
\expandafter\def\csname valuepbControlledDiff\endcsname{8}
\expandafter\def\csname valuepbConvTPS\endcsname{159.7}
\expandafter\def\csname valuepbCpuConv\endcsname{57.18}
\expandafter\def\csname valuepbCpuExact\endcsname{62.35}
\expandafter\def\csname valuepbCpuG\endcsname{2.03}
\expandafter\def\csname valuepbCpuH\endcsname{9.05}
\expandafter\def\csname valuepbD\endcsname{215.36}
\expandafter\def\csname valuepbDecodeLayers\endcsname{3}
\expandafter\def\csname valuepbDelta\endcsname{40.23}
\expandafter\def\csname valuepbDiff\endcsname{1,775}
\expandafter\def\csname valuepbDots\endcsname{786,432}
\expandafter\def\csname valuepbFiddler\endcsname{134.14}
\expandafter\def\csname valuepbFiddlerRegret\endcsname{0.345}
\expandafter\def\csname valuepbFit\endcsname{15}
\expandafter\def\csname valuepbFixedDeltaH\endcsname{0.875}
\expandafter\def\csname valuepbFixedHC\endcsname{102.86}
\expandafter\def\csname valuepbFixedHE\endcsname{105.60}
\expandafter\def\csname valuepbFixedTC\endcsname{103.26}
\expandafter\def\csname valuepbFixedTE\endcsname{104.23}
\expandafter\def\csname valuepbFreeG\endcsname{5.70}
\expandafter\def\csname valuepbFreeH\endcsname{2.29}
\expandafter\def\csname valuepbFreeHRound\endcsname{2.3}
\expandafter\def\csname valuepbGConv\endcsname{96.99}
\expandafter\def\csname valuepbGap\endcsname{-0.04}
\expandafter\def\csname valuepbGate\endcsname{102.52}
\expandafter\def\csname valuepbGateCost\endcsname{87.00}
\expandafter\def\csname valuepbGateDiff\endcsname{1,697}
\expandafter\def\csname valuepbGateMiss\endcsname{89.85}
\expandafter\def\csname valuepbGateRegret\endcsname{0.172}
\expandafter\def\csname valuepbGateTotalPass\endcsname{8}
\expandafter\def\csname valuepbHConv\endcsname{100.19}
\expandafter\def\csname valuepbHetero\endcsname{102.48}
\expandafter\def\csname valuepbHigh\endcsname{4.084}
\expandafter\def\csname valuepbHighD\endcsname{46.47}
\expandafter\def\csname valuepbHighGate\endcsname{0.932}
\expandafter\def\csname valuepbHighH\endcsname{54.48}
\expandafter\def\csname valuepbHighRatio\endcsname{0.853}
\expandafter\def\csname valuepbLayers\endcsname{5}
\expandafter\def\csname valuepbLow\endcsname{3.495}
\expandafter\def\csname valuepbLower\endcsname{1.50}
\expandafter\def\csname valuepbMean\endcsname{3.716}
\expandafter\def\csname valuepbMicroK\endcsname{16}
\expandafter\def\csname valuepbMicroNew\endcsname{1435.8}
\expandafter\def\csname valuepbMicroOld\endcsname{1789.8}
\expandafter\def\csname valuepbMicroPad\endcsname{1837.9}
\expandafter\def\csname valuepbMicroSave\endcsname{19.78}
\expandafter\def\csname valuepbMid\endcsname{3.00}
\expandafter\def\csname valuepbMiss\endcsname{89.79}
\expandafter\def\csname valuepbMixed\endcsname{22}
\expandafter\def\csname valuepbMixedLayers\endcsname{2}
\expandafter\def\csname valuepbNew\endcsname{300.20}
\expandafter\def\csname valuepbOld\endcsname{313.89}
\expandafter\def\csname valuepbOnlineConv\endcsname{18}
\expandafter\def\csname valuepbOnlineExact\endcsname{20}
\expandafter\def\csname valuepbOnlineExactRows\endcsname{6,400}
\expandafter\def\csname valuepbOnlineMain\endcsname{45}
\expandafter\def\csname valuepbOnlineMismatch\endcsname{1,246}
\expandafter\def\csname valuepbOnlineRows\endcsname{5,760}
\expandafter\def\csname valuepbPass\endcsname{2}
\expandafter\def\csname valuepbPassSave\endcsname{11.75}
\expandafter\def\csname valuepbPolicies\endcsname{5}
\expandafter\def\csname valuepbPrefixOnly\endcsname{10,060}
\expandafter\def\csname valuepbRate\endcsname{4.50}
\expandafter\def\csname valuepbRead\endcsname{59.27}
\expandafter\def\csname valuepbReadsNew\endcsname{56,687}
\expandafter\def\csname valuepbReadsOld\endcsname{64,234}
\expandafter\def\csname valuepbRegret\endcsname{0.138}
\expandafter\def\csname valuepbRegretConv\endcsname{0.044}
\expandafter\def\csname valuepbRegretShort\endcsname{0.14}
\expandafter\def\csname valuepbRetain\endcsname{97.8}
\expandafter\def\csname valuepbRounds\endcsname{2}
\expandafter\def\csname valuepbRows\endcsname{2,064}
\expandafter\def\csname valuepbSave\endcsname{4.36}
\expandafter\def\csname valuepbSeedFail\endcsname{12152027}
\expandafter\def\csname valuepbSeeds\endcsname{3}
\expandafter\def\csname valuepbSpeed\endcsname{2.10}
\expandafter\def\csname valuepbSpin\endcsname{150000}
\expandafter\def\csname valuepbSpinBase\endcsname{152.02}
\expandafter\def\csname valuepbSpinD\endcsname{144.75}
\expandafter\def\csname valuepbSpinEnergy\endcsname{-0.74}
\expandafter\def\csname valuepbSpinLow\endcsname{150.89}
\expandafter\def\csname valuepbSpinMiss\endcsname{89.932}
\expandafter\def\csname valuepbSpinOff\endcsname{0}
\expandafter\def\csname valuepbSpinPkOff\endcsname{62.52}
\expandafter\def\csname valuepbSpinPkOn\endcsname{62.22}
\expandafter\def\csname valuepbSpinPkg\endcsname{0.48}
\expandafter\def\csname valuepbSpinQ\endcsname{-2.21}
\expandafter\def\csname valuepbStage\endcsname{184.88}
\expandafter\def\csname valuepbSteps\endcsname{128}
\expandafter\def\csname valuepbTPS\endcsname{156.1}
\expandafter\def\csname valuepbTaxG\endcsname{0.94}
\expandafter\def\csname valuepbTaxGRound\endcsname{0.9}
\expandafter\def\csname valuepbTaxH\endcsname{2.67}
\expandafter\def\csname valuepbTaxHR1\endcsname{4.68}
\expandafter\def\csname valuepbTaxHR2\endcsname{0.67}
\expandafter\def\csname valuepbTaxHRound\endcsname{2.7}
\expandafter\def\csname valuepbTheta\endcsname{0.10}
\expandafter\def\csname valuepbTie\endcsname{2}
\expandafter\def\csname valuepbTileOutputs\endcsname{12,165,120}
\expandafter\def\csname valuepbTok\endcsname{40.41}
\expandafter\def\csname valuepbTotalPass\endcsname{8}
\expandafter\def\csname valuepbTpotDiff\endcsname{17.7}
\expandafter\def\csname valuepbTrials\endcsname{3}
\expandafter\def\csname valuepbWorkers\endcsname{14}
\expandafter\def\csname valuepenalty\endcsname{0.26}
\expandafter\def\csname valuepfcov\endcsname{100}
\expandafter\def\csname valuepfhit\endcsname{97.6}
\expandafter\def\csname valuepfwire\endcsname{441.8}
\expandafter\def\csname valuephys\endcsname{16}
\expandafter\def\csname valuepositions\endcsname{8,000}
\expandafter\def\csname valueprior\endcsname{2}
\expandafter\def\csname valuepromote\endcsname{0.46}
\expandafter\def\csname valueproxy\endcsname{5.5390625}
\expandafter\def\csname valuepubcohort\endcsname{16}
\expandafter\def\csname valueqfdyn\endcsname{36.29}
\expandafter\def\csname valueqsAttention\endcsname{6}
\expandafter\def\csname valueqsBS\endcsname{1}
\expandafter\def\csname valueqsBefore\endcsname{2,051}
\expandafter\def\csname valueqsCandidates\endcsname{513}
\expandafter\def\csname valueqsCrossElements\endcsname{191,454,720}
\expandafter\def\csname valueqsCrossFork\endcsname{3}
\expandafter\def\csname valueqsCrossHEFork\endcsname{3}
\expandafter\def\csname valueqsCrossHistory\endcsname{2,240}
\expandafter\def\csname valueqsCrossStep\endcsname{5}
\expandafter\def\csname valueqsCrossTasks\endcsname{4}
\expandafter\def\csname valueqsCrossUnequal\endcsname{183,712,987}
\expandafter\def\csname valueqsDesc\endcsname{1}
\expandafter\def\csname valueqsEdge\endcsname{2,052}
\expandafter\def\csname valueqsEdgeTokens\endcsname{1}
\expandafter\def\csname valueqsFirstDiff\endcsname{234,638}
\expandafter\def\csname valueqsHit\endcsname{0}
\expandafter\def\csname valueqsInterventionTrials\endcsname{72}
\expandafter\def\csname valueqsK\endcsname{512}
\expandafter\def\csname valueqsNative\endcsname{6}
\expandafter\def\csname valueqsOrderedBaseline\endcsname{6}
\expandafter\def\csname valueqsOrders\endcsname{6}
\expandafter\def\csname valueqsOverlap\endcsname{0}
\expandafter\def\csname valueqsPrior\endcsname{1}
\expandafter\def\csname valueqsPrompt\endcsname{2,048}
\expandafter\def\csname valueqsQuery\endcsname{1}
\expandafter\def\csname valueqsRepeats\endcsname{6}
\expandafter\def\csname valueqsSets\endcsname{1}
\expandafter\def\csname valueqsSorted\endcsname{1}
\expandafter\def\csname valueqsStride\endcsname{4}
\expandafter\def\csname valuequota\endcsname{8}
\expandafter\def\csname valuerecency\endcsname{0.35}
\expandafter\def\csname valueresBonus\endcsname{0.39}
\expandafter\def\csname valueresBonusBig\endcsname{0.015}
\expandafter\def\csname valueresBudget\endcsname{15}
\expandafter\def\csname valueresCut\endcsname{8}
\expandafter\def\csname valueresDynHi\endcsname{25.31}
\expandafter\def\csname valueresDynLo\endcsname{21.45}
\expandafter\def\csname valueresEvents\endcsname{6,861,817}
\expandafter\def\csname valueresGiB\endcsname{136.49}
\expandafter\def\csname valueresHigh\endcsname{19.55}
\expandafter\def\csname valueresHot\endcsname{1,470}
\expandafter\def\csname valueresLarge\endcsname{23}
\expandafter\def\csname valueresLow\endcsname{3.51}
\expandafter\def\csname valueresMillion\endcsname{6.86}
\expandafter\def\csname valueresRare\endcsname{18}
\expandafter\def\csname valueresRows\endcsname{47,530}
\expandafter\def\csname valueresSlowHi\endcsname{3.14}
\expandafter\def\csname valueresSlowLo\endcsname{0.20}
\expandafter\def\csname valueresSteps\endcsname{9,944}
\expandafter\def\csname valueresThresholdA\endcsname{4}
\expandafter\def\csname valueresThresholdB\endcsname{8}
\expandafter\def\csname valueresThresholdC\endcsname{16}
\expandafter\def\csname valueresThresholdD\endcsname{32}
\expandafter\def\csname valueresTraces\endcsname{9}
\expandafter\def\csname valueresTracesBig\endcsname{3}
\expandafter\def\csname valuereuse\endcsname{0.07}
\expandafter\def\csname valuereversebf\endcsname{0.995}
\expandafter\def\csname valuereversebf23\endcsname{0.982}
\expandafter\def\csname valuereversefp\endcsname{0.990}
\expandafter\def\csname valuerevora\endcsname{0.890}
\expandafter\def\csname valuesamples\endcsname{6035}
\expandafter\def\csname valuesens3\endcsname{3.37}
\expandafter\def\csname valuesens4\endcsname{1.68}
\expandafter\def\csname valueslo\endcsname{500}
\expandafter\def\csname valuesm\endcsname{86}
\expandafter\def\csname valuestagereuse\endcsname{96.03}
\expandafter\def\csname valuestressfloor\endcsname{95}
\expandafter\def\csname valuesubexp\endcsname{-6}
\expandafter\def\csname valuetail\endcsname{10}
\expandafter\def\csname valuetaxfp\endcsname{11.0}
\expandafter\def\csname valuetaxhi\endcsname{13.5}
\expandafter\def\csname valuetaxpeak\endcsname{29.9}
\expandafter\def\csname valuetcells\endcsname{10}
\expandafter\def\csname valuetcms\endcsname{33.12}
\expandafter\def\csname valuetcpositions\endcsname{3,200}
\expandafter\def\csname valuetight\endcsname{300}
\expandafter\def\csname valuetopk\endcsname{8}
\expandafter\def\csname valuetorch\endcsname{2.14.0+cu130}
\expandafter\def\csname valuetotal3\endcsname{654}
\expandafter\def\csname valuetotal4\endcsname{654}
\expandafter\def\csname valuetriton\endcsname{3.8.0}
\expandafter\def\csname valuett\endcsname{10}
\expandafter\def\csname valueunmany\endcsname{536.75}
\expandafter\def\csname valueunmax\endcsname{80}
\expandafter\def\csname valueunone\endcsname{6.75}
\expandafter\def\csname valueuvadelta\endcsname{0.000000}
\expandafter\def\csname valueuvaflip\endcsname{0.00}
\expandafter\def\csname valueuvamatch\endcsname{128}
\expandafter\def\csname valueuvaours\endcsname{45.20}
\expandafter\def\csname valueuvaspeed\endcsname{2.64}
\expandafter\def\csname valueuvatok\endcsname{17.10}
\expandafter\def\csname valueuvatotal\endcsname{128}
\expandafter\def\csname valuevllm\endcsname{0.35.0rc1.dev879+g926d5b192}
\expandafter\def\csname valuevn\endcsname{120}
\expandafter\def\csname valuevp\endcsname{85,322}
\expandafter\def\csname valuevr\endcsname{108,769}
\expandafter\def\csname valuevw\endcsname{163}
\expandafter\def\csname valuewa\endcsname{512}
\expandafter\def\csname valuewait\endcsname{172.9}
\expandafter\def\csname valuewb\endcsname{64}
\expandafter\def\csname valuewbig\endcsname{8}
\expandafter\def\csname valuewc\endcsname{448}
\expandafter\def\csname valuewd\endcsname{128}
\expandafter\def\csname valuewe\endcsname{2}
\expandafter\def\csname valuewfirst\endcsname{-9}
\expandafter\def\csname valuewgrid\endcsname{-11}
\expandafter\def\csname valuewire0\endcsname{58.3}
\expandafter\def\csname valuewire1\endcsname{6.3}
\expandafter\def\csname valuewire2\endcsname{448.2}
\expandafter\def\csname valuewire3\endcsname{511.6}
\expandafter\def\csname valuewire4\endcsname{15.7}
\expandafter\def\csname valuewold\endcsname{-1}
\expandafter\def\csname valuewoldgrid\endcsname{-14}
\expandafter\def\csname valuewsmall\endcsname{-13}

\makeatletter
\let\tableinput\@@input
\makeatother
\newcommand{\ev}[1]{\csname value#1\endcsname}
\newcommand{\gain}[1]{\ev{#1}$\times$}
\newcommand{\sys}{TwinCore}
\newcommand{\code}[1]{\texttt{#1}}
\newcommand{\qf}{Qwen4}
\newcommand{\qb}{Omni}

\begin{document}
\raggedbottom
\makeatletter
\clubpenalty=\@M
\widowpenalty=\@M
\displaywidowpenalty=\@M
\makeatother
\title[TwinCore]{TwinCore: Native-Exact Heterogeneous CPU--GPU Serving for Memory-Constrained MoE Models}
\author{Can Xiao}
\affiliation{\institution{Beihang University}\city{Beijing}\country{China}}
\email{volcaxiaoc@buaa.edu.cn}
\author{Kangda Cui}
\affiliation{\institution{Beihang University}\city{Beijing}\country{China}}
\email{kangdacui@buaa.edu.cn}
\author{Renpeng Zhang}
\affiliation{\institution{Beihang University}\city{Beijing}\country{China}}
\email{ZY2406235@buaa.edu.cn}
\author{Huage Deng}
\affiliation{\institution{Tencent}\city{Shenzhen}\country{China}}
\email{dhg1059830755@gmail.com}
\author{Bo Jiang}
\authornote{Corresponding authors.}
\affiliation{\institution{Beihang University}\city{Beijing}\country{China}}
\email{jiangbo@buaa.edu.cn}
\author{Lei Wang}
\authornotemark[\value{footnote}]
\affiliation{\institution{Beihang University}\city{Beijing}\country{China}}
\email{wanglei@buaa.edu.cn}
\renewcommand{\shortauthors}{Can Xiao et al.}
\begin{abstract}
Offloading cold experts of Mixture-of-Experts (MoE) models to the CPU avoids PCIe transfers under tight VRAM budgets, yet standard CPU kernels differ subtly from GPU Tensor Core math, altering greedy trajectories and invalidating cached GPU prefixes. We ask whether a CPU can run cold experts at serving speed while matching a deployed GPU's pre-sampling logits bit-for-bit.

We present \sys{}, which maps output channels onto AVX2 lanes to mirror native Tensor Core and fused-activation arithmetic, shares one host weight layout with the GPU to avoid duplication and repacking, and pairs an eligibility gate with in-place GPU recovery under the VRAM cap.

On Qwen4-35B-A3B-FP8 and the BF16 text thinker of Qwen3-Omni-30B-A3B-Instruct, \sys{} matches native logits bit-for-bit on every eligible step. At batch~\ev{maxbs} (\ev{fpbudget}~GiB, FP8), it reaches \ev{pbTPS}~tok/s (\gain{pbSpeed} over GPU staging), retains \ev{pbRetain}\% of conventional hybrid throughput (\ev{pbConvTPS}~tok/s), and improves online serving throughput (\ev{lvTok}\% median); on BF16 (\ev{bfbudget}~GiB), it reaches \gain{paDroundbf} over staging. On shared-pool vLLM multi-turn chat (BF16, batch~\ev{acChatB}), \sys{} raises prefix reuse from \ev{acChatC} to \ev{acChatE} tokens/request, cutting time to first visible token by \ev{acChatSave}\% (\gain{acChatRatio} first-token throughput). End-to-end cache gains rely on shared native prefix pools and deterministic reference execution.
\end{abstract}
\maketitle

\section{Introduction}
Offloading cold MoE experts to the CPU saves PCIe transfers, yet when a GPU worker resumes a conversation from a native prefix cache, one divergent greedy token invalidates every later cached key even if the answer stays correct.

In a \ev{divn}-task audit on Qwen4-35B-A3B-FP8 (\qf{}), conventional CPU execution changed \ev{divdiff} trajectories and \ev{divflips} verdicts, breaking a capitalization test while fixing a recurrence elsewhere. Aggregate accuracy hides this drift and the cost of resuming generation.

\paragraph{When does a changed token cost time?}
With automatic prefix caching off, a constrained \qf{} target spends \ev{kvMeanC}~ms rebuilding a missing suffix, while fusing suffix and query on resident experts leaves \ev{fxRSaved}~ms to save. On the BF16 text thinker of Qwen3-Omni-30B-A3B-Instruct (\qb{}) at batch~\ev{acChatB}, a shared native vLLM chat pool returns the first visible token in \ev{acChatEm}~ms for \sys{} versus \ev{acChatCm}~ms for conventional histories (\gain{acChatRatio} first-token throughput); private branches see almost no gap.

\paragraph{Why execute a cold expert locally?}
A \qf{} FP8 expert spans \ev{fpmib}~MiB and an \qb{} BF16 expert \ev{bfmib}~MiB. Given inputs and routing metadata, a CPU worker returns only \ev{outkib}~KiB per weighted row. Concurrent agents or search branches can touch many experts with few consumers per transfer~\cite{fiddler,hyb,apex,hetero}.

\begin{figure*}[t]
\centering\includegraphics[width=\textwidth]{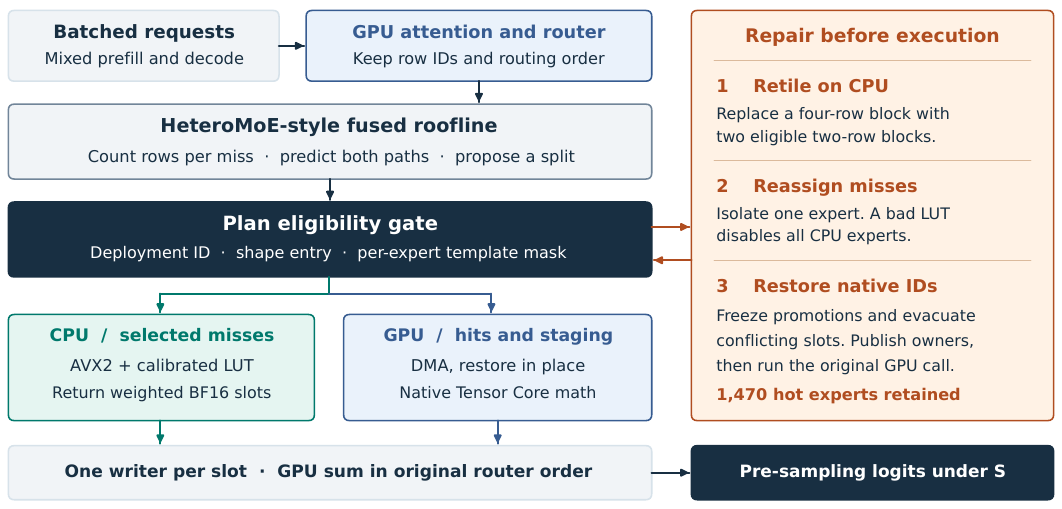}
\caption{Execution of an eligible layer. The dispatcher assigns each slot once. Repair retains the hot set at the tested \ev{fpbudget}~GiB cap.}
\Description{Attention and routing feed a fused cost model. The gate admits the plan or changes a CPU tile, moves one expert or restores the native layer.}
\label{fig:arch}
\end{figure*}

\paragraph{The reference changes the problem.}
IsoMoE targets CPU arithmetic~\cite{iso}. Infernix offers a shared integer rule~\cite{infernix}. Both can differ from an existing GPU service. A GPU instruction simulator~\cite{hawk,mma} still has to finish an entire expert before its competing weight transfer to help online.

\paragraph{When a plan stops being eligible.}
Whole-layer fallback stalls unrelated work. Reinstating a GPU projection can also require addresses now occupied by hot experts. If native attention itself varies, as at \ev{qsEdge} visible Qwen4 tokens, even that fallback cannot recover a unique answer.

Figure~\ref{fig:arch} summarizes \sys{}. We define an exactness contract and study its prefix reuse, build native-exact vertical AVX2 kernels sharing one host weight layout, and derive a space bound for restoring native GPU operators after local checks fail.

\section{Related work}
\begin{table*}[t]
\caption{Assignment rules ported to a common backend and related systems. Timings for Fiddler, Apex and HeteroMoE cover only the specified proxies.}
\label{tab:near}
\centering\small
\begin{tabular}{@{}>{\raggedright\arraybackslash}p{.183\linewidth}>{\raggedright\arraybackslash}p{.362\linewidth}>{\raggedright\arraybackslash}p{.395\linewidth}@{}}
\toprule
Prior system & Prior mechanism & What is compared or held fixed here\\
\midrule
Fiddler~\cite{fiddler} & CPU execution can replace a cold transfer. & We port the published per-miss threshold, omitting static placement and the Mixtral engine.\\
HybriMoE~\cite{hyb}, DALI~\cite{dali} & Load balancing, prefetch and adaptive caching. & Policies share our cache implementation. Neither prior engine is a timed baseline.\\
Apex~\cite{apex} & Search a prefix of misses by token load using updated device rates. & We port the current-layer rule, excluding its speculative queue, eviction policy and BF16 software stack.\\
HeteroMoE~\cite{hetero} & Fused CPU roofline and overlapped GPU finish time. & We fit the model locally. We omit per-arrival launches, multi-expert prefetch, transfer ring and GGUF/VNNI kernels.\\
RankServe~\cite{rankserve} & Temporary execution and residency are distinct for variable-rank experts. & We retain the original matrices and protect the resulting arithmetic across placements.\\
Wang et al.~\cite{wang} & Stream-loading prefill, local phase separation and AVX-512 GEMV. & Our workstation interleaves query and decode rows and uses AVX2 cold execution.\\
Ferry~\cite{ferry}, Ostinato~\cite{ostinato} & Coordinate movement or borrow idle buffers across phases. & Recovery reconstructs the deployed operator's original indices while preserving the hot set.\\
KT-Kernel~\cite{kt,avx}, ONNX Runtime~\cite{ort} & Public CPU kernels and shared low-bit expert layouts. & We time a KT-Kernel integration. ONNX Runtime provides a layout and execution precedent.\\
\bottomrule
\end{tabular}
\end{table*}

\paragraph{Placement and data movement.}
Table~\ref{tab:near} distinguishes scheduling proxies from software integrations. MoE-APEX changes miss precision~\cite{moeapex}, ReMoE tunes the router~\cite{remoe} and ZipMoE combines lossless compression with cache-affinity scheduling~\cite{zipmoe}. We keep the deployed weights and routing rule.

PDScope and Wang et al. address phase costs~\cite{pdscope,wang}. VAMP and tierstream manage memory tiers~\cite{vamp,tier}. Apto, Alcor and DualCol address contention, imbalance and projection partitioning~\cite{apto,alcor,dualcol}. Our recovery needs specific physical addresses.

\paragraph{Arithmetic and layout.}
IsoMoE also supports dynamic swaps, activation lookup and ordered merging~\cite{iso}. Infernix combines integer tile sums on its exact path~\cite{infernix,infwide}. ONNX Runtime CUDA Plugin EP \ev{ortver} shares low-bit banks~\cite{ort}. Krasis tested device repacking in a scratch ring~\cite{krasis}. GLM-Flash-Lite assigns cold misses to AVX2~\cite{glm}.

Hawkeye, MMA-Sim and Tensor Core models characterize native matrix arithmetic~\cite{hawk,mma,mmasim,accurate}. FPRaker studies the cost of ineffective terms~\cite{raker}. Kernel reconstruction, CPU verification, operator conformance and FP8 simulation~\cite{kernel,verify,intconf,mmaemu} motivate checking the complete routed computation.

\paragraph{Determinism.}
Vosti verifies invariance including KV reuse for supported kernels~\cite{vosti}. SamePath spans vendors~\cite{samepath}. BitExact LLM and Certunda specify common arithmetic~\cite{bitexact,cert}. Work on cache-induced divergence, speculation and trace controls~\cite{path,llmforty,spmoe,agent} motivates separating the generation of a history from its reuse.

Myla and Intel GPU offload examine host handoffs~\cite{myla,intel}. Placement and frequency control can save energy~\cite{dynamo,throttle,green,ener}.
\section{What must remain unchanged?}
\label{sec:contract}
\begin{table*}[t]
\caption{Three references for equality. The Infernix column describes the exact W8A16 route. Its wide prompt fast path can select different arithmetic~\cite{infwide}.}
\label{tab:contract}
\centering\small
\begin{tabular}{@{}>{\raggedright\arraybackslash}p{.143\linewidth}>{\raggedright\arraybackslash}p{.25\linewidth}>{\raggedright\arraybackslash}p{.25\linewidth}>{\raggedright\arraybackslash}p{.295\linewidth}@{}}
\toprule
 & IsoMoE~\cite{iso} & Infernix~\cite{infernix} & TwinCore\\
\midrule
Reference & KTransformers CPU expert & Shared encoded integer sum & Deployed GPU under $K,S$\\
Expert math & GPU follows the CPU's ordered BF16 pair operations & Integer tile sums, wide combination and final rounding & CPU follows the GPU's group alignment, truncation and scale order\\
Weight path & Both kernels consume CPU-ordered compressed bytes & Cached records feed GPU and CPU implementations & CPU reads packed stripes. GPU restores native order in the destination slot.\\
Observable & Placement-invariant CPU result & Agreement under the shared rule & All pre-sampling logit bytes of the existing GPU deployment\\
\bottomrule
\end{tabular}
\end{table*}

\subsection{A reference for a running service}
Deployment $K$ fixes the checkpoint, hardware, runtime, kernels, precision and numerical rules. Schedule $S$ fixes inputs, admissions, row order, query lengths, positions, masks and KV history. Plan $P$ chooses expert residence, device and implementation. For each request $i$ and output position $t$, we require
\begin{equation}
 \operatorname{bytes}(L^P_{t,i}(K,S)) =
 \operatorname{bytes}(L^{\mathrm{GPU}}_{t,i}(K,S)).
 \label{eq:contract}
\end{equation}
\emph{Precondition.} The native GPU must itself yield unique bytes on the input domain under $(K,S)$. Schedule matching fixes presented rows, leaving internal reduction order to the operator. If two native runs disagree, the regime is ineligible for whole-model equality. Finite agreement only supports the tested cases.

Our verifier recomputes routes and greedy tokens at the observed grouping. We check finite logits, maximum error and byte digests, widening to FP32 losslessly where needed. Online a CPU expert runs once. GPU projections skip its slots, although activation may span unused slots.

\paragraph{Why preserve a schedule?}
Faster service changes admissions. Independent bursts shared just \ev{cross4}/\ev{total4} identical \qf{} rows and \ev{cross3}/\ev{total3} on \qb{}. Each matched its own native reference. Reuse additionally requires valid KV state in a pool holding the canonical prefix.

\subsection{The unit of substitution}
Each of \ev{topk} logical slots identifies a token, rank, expert and weight. Given identical hidden and KV state, unchanged routing produces identical inputs. If each writer returns the same weighted BF16 bytes once, the GPU reads the same sequence. Induction over layers with identical greedy tie-breaking preserves tokens and state.

\subsection{An exact sum can fail the reference}
Table~\ref{tab:contract} separates the choice of reference from agreement between devices. An Ada E4M3FN witness has unit scales and zero initial sum. Its only nonzero pairs are
\[
 x=(\ev{paWxsmall}/\ev{paWxden},\ev{paWxbig}/\ev{paWxden}),\quad
 w=(\ev{paWwbig},\ev{paWxsmall}/\ev{paWwden}).
\]
At zero-based row \ev{paWrow}, column \ev{paWcol}, native FP8 yields $\ev{paWnative}/\ev{paWden}$, a BF16 midpoint rounding to \code{\ev{paWgpu}}. The exact sum $\ev{paWexact}/\ev{paWden}$ rounds to \code{\ev{paWint}}, as does a separate BF16 hardware probe.

Infernix encodes these operands losslessly and its integer rule predicts the rational sum~\cite{infernix}. This retrospective witness separates the rules without estimating frequency or throughput.

\section{Executing a complete expert on the host}
\label{sec:kernel}
One writer per slot and the original GPU sum order are structural requirements. We qualify each writer empirically with dot-product, activation and full-expert tests.
\subsection{Preserving a reduction group}
Following Tensor Core models~\cite{mma,mmasim,accurate,hawk}, let $e$ denote the unbiased exponent. An FP8 subnormal retains its value but aligns at exponent $\ev{subexp}$. For group $G$ and accumulator $c$, select the grid before significand carry. Writing $T_u(z)=u\operatorname{trunc}(z/u)$ toward zero gives
\begin{align}
 E&=\max\left\{\lfloor\log_2 |c|\rfloor,\max_{j\in G}\big(e(x_j)+e(w_j)\big)\right\},\nonumber\\
 u&=2^{E-p},\qquad c'=T_u(c)+\sum_{j\in G}T_u(x_jw_j).\nonumber
\end{align}
We omit zeros in the maximum and return zero for an empty sum. Ada FP8 uses $|G|=\ev{fg}$ and $p=\ev{fpfrac}$. In the witness, the first pair sets the grid and the second loses one denominator unit. Normalizing subnormals fails \ev{missed}/\ev{held} held-out dots. Applying the MMA-Sim rule~\cite{mmasim} matches all.

The next alignment can absorb intermediate truncation if it preserves the leading exponent and uses an equally coarse or coarser grid. At the end of each \ev{block}-column block we clear \ev{tail} low mantissa bits, apply the input scale and preserve the fused weight-scale multiply-add across blocks.

On Ada and Ampere, BF16 uses groups of \ev{bg}, $p=\ev{frac}$ and conversion toward zero to FP32 per group. Workers restore rounding before activation. Each device matches its own \ev{bfhold} tests on zeros and normals with exponent magnitudes up to \ev{inrange} (\ev{accrange} for initial accumulators). Overflow, arbitrary underflow and nonfinite inputs remain outside this evidence.

\begin{figure*}[t]
\centering\includegraphics[width=\textwidth]{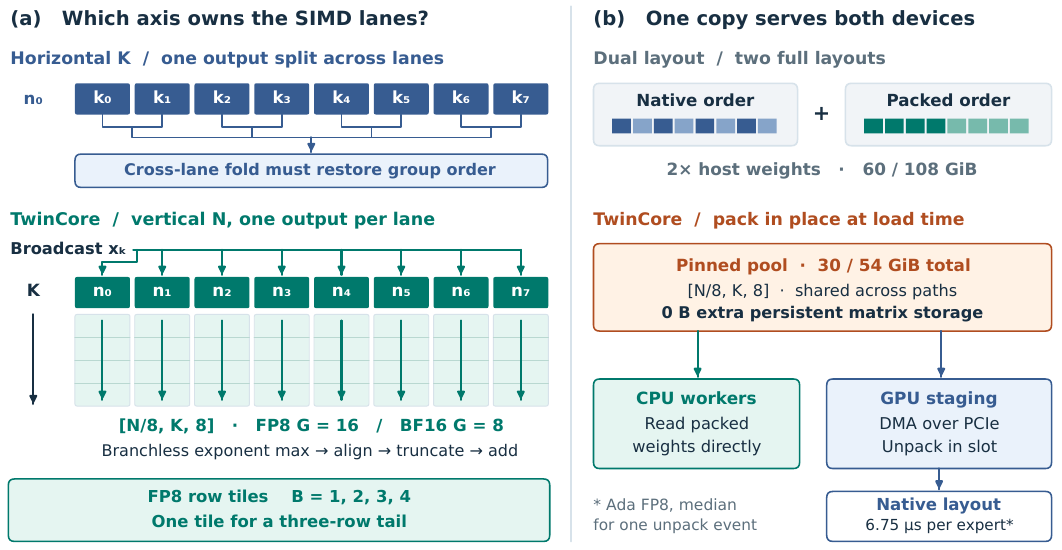}
\caption{(a) Each vertical SIMD lane retains its own reduction history. (b) Both devices consume one weight stripe. The Ada FP8 unpack time excludes DMA.}
\Description{Eight lanes first hold consecutive terms of one dot product. In the vertical layout they follow independent output channels down the input axis. A shared pool feeds CPU reads and GPU slot restoration.}
\label{fig:layout}
\end{figure*}

\subsection{Vectorizing the output dimension}
Horizontal SIMD splits a dot product across lanes and must recover its group maximum and reduction order. Storing $[N/\ev{lanes},K,\ev{lanes}]$ stripes lets each AVX2 lane follow one output down the reduction dimension $K$ (Figure~\ref{fig:layout}). We use this familiar SIMD mapping~\cite{xnn,hetero,iso} to preserve each lane's arithmetic history.

We broadcast each input, shuffle out weight exponents, distinguish zeros from subnormals and take signed maxima per lane. Truncating conversions and integer sums precede rescaling. Rows in a tile share weight loads. A native $B=\ev{pbB}$ tile replaces a two-row pass and a singleton pass without padding.

\subsection{Finite activation tests and weighted output}
A \ev{lut}~KiB table maps all \ev{entries} BF16 gate encodings to FP32 entries. For \qf{} we fit SiLU and quantization order to the fused path. Several orders tie on calibration. The selected order matches \ev{nscale} independent scales and \ev{nquant} quantized activations. For \qb{}, a unit up operand exposes rounded BF16 SiLU. The CPU looks up that value, multiplies by the actual up operand and rounds again. All \ev{actn} held-out trials agree for finite gates with $|\mathrm{gate}|<\ev{gatebound}$. Complete address coverage leaves most gate/up pairs untested.

The down projection consumes these activations and, for FP8, their group scales. The worker applies the route weight and returns a BF16 vector per assigned slot. GPU scatter restores the original sum order. Device-local partial sums would change the tree.

\subsection{One persistent host copy}
We pack pinned slabs at load time. CPU workers read them directly. DMA fills a GPU miss slot, where a thread block reads a stripe, synchronizes and writes native order in place (\ev{unone}~$\mu$s per isolated FP8 expert). Hits need no conversion. Extra persistent matrices occupy \ev{paExtra}~B, saving \ev{paRAMfp}/\ev{paRAMbf}~GiB. Tables, scales, activations, KV state and workspace remain.

\section{From a proposed split to an eligible plan}
\label{sec:plan}
\subsection{Why use a HeteroMoE-style fused roofline?}
A scheduler that stages too much can hide arithmetic overhead. HeteroMoE's fused model~\cite{hetero} gives the lowest mean exact split regret among \ev{pbPolicies} tested rules (\ev{pbRegret}~ms/layer, Figure~\ref{fig:policy}). We adopt this rule and fix the cache implementation, worker pool, streams and slot protocol.

For $n$ input rows, remove hits and useful prefetches. Sort the $M$ remaining misses by descending effective row count $m_i$, staging the first $p$. Above \ev{manmid} FP8 rows, hashes identify potential duplicates. Coalescing requires byte equality of inputs, scales, expert IDs and mixture weights and preserves an inverse slot map.

For nonempty CPU work, the estimated CPU time and split are
\begin{align}
 W(p)&=\sum_{i>p} m_i,\nonumber\\
 C(p)&=c_0+\max\{t_r(M-p+\theta p),\,t_wW(p)\},\nonumber\\
 p^*&=\arg\min_{0\le p\le M}\max\{C(p),G(p)\}.\nonumber
\end{align}
Set $C(M)=0$. The $\theta p$ term accounts for host memory contention. Higher IDs win GPU ties. Using uncoalesced rows, $G$ adds launch cost to the larger of total kernel time and the last transfer's completion plus its kernel. Actual DMA groups by expert ID. Resident first projections can overlap staging. We fit each arithmetic path separately.

We update decayed frequency even on CPU visits, break ties by recency and promote only staged demand misses. A next-layer predictor alternates buffers. Exchanging winner and victim addresses saves a promotion copy but scatters residents across the former staging region.

\begin{table*}[t]
\caption{Deployment coverage. The policy study compares assignment rules in a common executor. The APC experiments use distinct source and destination controls. Dashes denote unmeasured cells.}
\label{tab:coverage}
\centering\small
\begin{tabular*}{\linewidth}{@{\extracolsep{\fill}}llll@{}}
\toprule
Experiment & RTX 5880 Ada, \qf{} FP8 & RTX 5880 Ada, \qb{} BF16 & RTX 3060 Ampere, BF16 layer\\
\midrule
Earlier joint dispatcher & \ev{divn} downstream tasks & --- & ---\\
Earlier admission policy & vLLM UVA, RAPL, arrivals & KT-Kernel, RAPL, arrivals & ---\\
Kernel layout and crossover & TC-Gate & TC-Gate & ---\\
Policy and arithmetic tax & Direct $B=\ev{pbB}$, fixed masks & --- & ---\\
Mechanism A, guarded default & Recovery, \ev{madown} joint-audit tasks & --- & ---\\
Variable output, \ev{lvMin}--\ev{lvMax} tokens & \ev{lvSeeds} seeds, \ev{lvWindows} windows & --- & ---\\
Fixed-cut restoration & \ev{kvTasks} tasks, split and fused & --- & ---\\
Native repeats and vLLM APC & Hybrid pages, QSA order & Code and chat, UVA & ---\\
Architecture check & Static full model & --- & Fixed routes, dual layout\\
\bottomrule
\end{tabular*}
\end{table*}

\subsection{Eligibility precedes execution}
Even route-block membership can select a different reduction in packed AWQ~\cite{routeblock,marlin}. We check the logical map and test our FP8 backend independently.

We bind device UUID, architecture, driver, runtime, model index and implementation hashes offline. The manifest also fixes strides, alignment, quantization, activation, merge, ISA, rounding and layout. We check the live table digest at configuration and assume immutability thereafter.

Row buckets end at \ev{mabucket0}, \ev{mabucket1}, \ev{mabucket2}, \ev{mabucket3} and \ev{maops}. Projection geometry changes above \ev{manmid}. Checking dispatch choices and preloading \ev{mapreload} sizes costs \ev{mawarm}~ms. An unexpected routed JIT miss stops the request. A changed reference requires rebinding.

Only lookup by $n$ is constant time. We check each candidate and may scan all residents on recovery. The gate extrapolates within buckets for \ev{matempl} tested CPU templates and the custom projection. Unknown variants are ineligible.

\paragraph{Local repair (Mechanism A).}
If a $B=\ev{mafour}$ tile loses eligibility, two $B=\ev{matwo}$ tiles preserve each row's reduction and slot. We stage just the affected expert if no template works. A shared table failure disables all CPU work. These repairs require a qualified GPU projection. If it too loses eligibility, sending more work to that projection cannot help.

\subsection{Recovering the original GPU operation}
\label{sec:recovery}

At \ev{fpbudget}~GiB, \qf{} partitions \ev{mapool} slots into \ev{mah} hot, \ev{maslots} demand and \ev{maprefetch} prefetch slots. Native addressing needs the active original IDs in the contiguous demand window. After promotions it may contain other layers' residents.

Let $E$ count demand slots, $T$ be the addresses required by active IDs and $r$ the residents inside $T$. At quiescence, resident and scratch addresses partition the pool excluding prefetch. Exactly $|T|-r$ scratch slots lie inside $T$. Since $|T|\le E$, the number outside satisfies
\begin{equation}
 E-(|T|-r)=E-|T|+r\ \ge\ r.
 \label{eq:space}
\end{equation}
Every conflict therefore has a distinct destination, even at saturation. This proves space, independent of numerical qualification.

\paragraph{Ordering.}
After synchronizing earlier readers, one dispatcher freezes promotion, drains the transfer stream and marks the address generation in progress. It scans all hot tables and pairs conflicts with outside destinations. Once copies complete, it updates owners, returns vacated addresses to scratch and publishes the next generation.

We populate the original-ID view from hits, prefetches and staged misses and invoke vLLM with the original weights, order and strides. Dispatch waits for the main stream before reuse. Equation~\ref{eq:space} covers matrices only. Descriptors, events, workspace and context still count toward the cap.

\paragraph{A simpler alternative.}
A permanent \ev{mareserve}~MiB reserve avoids evacuation but leaves \ev{marh} hot slots and requires copying promoted matrices. We include both effects and time conflict copies separately.
\section{When can a native pool reuse a history?}
\label{sec:handoff}
During a rollout, a destination may already have computed the same first turn on its GPU. A shared prompt alone does not supply the generated suffix. The next worker submits token IDs. The destination reuses its own state without transferring KV. We test vLLM automatic prefix caching (APC) and separately measure fixed checkpoints with APC off in Section~\ref{sec:prefix}.

\subsection{Qualify the reference before the handoff}
HE denotes \sys{} exact execution and HC conventional hybrid arithmetic. In each stack, we generate \ev{nrTokens} tokens per task under matched first-turn schedules, continuing past EOS if needed. Across \ev{nrRepeats} independent native runs and HE, no logit, route or token differs in the short cohorts. HC forks on \ev{nrQHCFork}/\ev{nrQTasks} \qf{} tasks (\ev{nrQLogits} logits per arm) and \ev{nrOHCFork}/\ev{nrOTasks} \qb{} tasks with Transformers and SDPA (\ev{nrOLogits} logits). In the vLLM stack, each Omni code or chat comparison covers \ev{nrVLogits} logits per arm. HC forks on \ev{nrVHCFork}/\ev{nrVTasks} code and \ev{nrChatHCFork}/\ev{nrChatTasks} chat histories. For \qf{} the \ev{acLimited}~GiB test regenerates all arms. At \ev{acResident}~GiB only the native pair is fresh. HE and HC histories there come from the verified archive. Each deployment is its own reference.

\paragraph{A counterexample before the first page.}
At \ev{qsBefore} visible tokens, \ev{qsRepeats} native repetitions of a \qf{} input produce one logit digest per APC setting (on or off). At \ev{qsEdge}, each setting yields \ev{qsNative} digests with \ev{qsHit} cached tokens. With \ev{qsStride} tokens per compressed block, sparse attention (QSA) first sees \ev{qsCandidates} candidates for \ev{qsK} slots. The first QSA layer's final query and selected multiset agree across runs, but we see \ev{qsOrders} orders and \ev{qsAttention} attention results. All runs still emit the same first token.

In a separate APC-off process we interleave native calls with ascending and descending block orders, preserving membership. At \ev{qsEdge} tokens, each fixed order yields \ev{qsSorted} digest across \ev{qsRepeats} trials. The two digests differ from one another and from every sampled native digest. The result implicates order without identifying a specific race. Sorting would define a new reference. In free generation from \ev{qsPrompt}-token prompts to \ev{qsCrossHistory}-token histories, pure native runs themselves fork on \ev{qsCrossFork}/\ev{qsCrossTasks} tasks. We exclude that live cross-page handoff from speed ratios.

\begin{table*}[t]
\caption{vLLM APC on a native pool except for the own-branch control. $H$ is mean history length, $n$ requests per source including repeats. Hit and ms columns report mean cached tokens and TTFT. Rate ratio compares HE/HC first-token throughput.}
\label{tab:apc}
\centering\small
\begin{tabular*}{\linewidth}{@{\extracolsep{\fill}}llrrrrrrrr@{}}
\toprule
Target & Pool and history & Batch & $H$ & $n$ & \textcolor{tche}{\bfseries HE hit} & \textcolor{tchc}{\bfseries HC hit} & \textcolor{tche}{\bfseries HE ms} & \textcolor{tchc}{\bfseries HC ms} & Rate ratio\\
\midrule
\qb{} & \textcolor{tcink}{\bfseries Chat, native} & \ev{acChatB} & \ev{acChatH} & \ev{acChatN} & \ev{acChatE} & \ev{acChatC} & \ev{acChatEm} & \ev{acChatCm} & \textcolor{tche}{\bfseries \gain{acChatRatio}}\\
 & Chat, own & \ev{acOwnB} & \ev{acOwnH} & \ev{acOwnN} & \ev{acOwnE} & \ev{acOwnC} & \ev{acOwnEm} & \ev{acOwnCm} & \gain{acOwnRatio}\\
 & Code, immediate & \ev{acDirectB} & \ev{acDirectH} & \ev{acDirectN} & \ev{acDirectE} & \ev{acDirectC} & \ev{acDirectEm} & \ev{acDirectCm} & \gain{acDirectRatio}\\
 & Code, re-primed & \ev{acFullB} & \ev{acFullH} & \ev{acFullN} & \ev{acFullE} & \ev{acFullC} & \ev{acFullEm} & \ev{acFullCm} & \gain{acFullRatio}\\
 & Early fork & \ev{acEarlyB} & \ev{acEarlyH} & \ev{acEarlyN} & \ev{acEarlyE} & \ev{acEarlyC} & \ev{acEarlyEm} & \ev{acEarlyCm} & \gain{acEarlyRatio}\\
 & Late fork & \ev{acLateB} & \ev{acLateH} & \ev{acLateN} & \ev{acLateE} & \ev{acLateC} & \ev{acLateEm} & \ev{acLateCm} & \gain{acLateRatio}\\
\midrule
\qf{} & Short, default & \ev{acShortB} & \ev{acShortH} & \ev{acShortN} & \ev{acShortE} & \ev{acShortC} & \ev{acShortEm} & \ev{acShortCm} & \gain{acShortRatio}\\
 & Below page & \ev{acZeroB} & \ev{acZeroH} & \ev{acZeroN} & \ev{acZeroE} & \ev{acZeroC} & \ev{acZeroEm} & \ev{acZeroCm} & \gain{acZeroRatio}\\
 & First full page & \ev{acPageB} & \ev{acPageH} & \ev{acPageN} & \ev{acPageE} & \ev{acPageC} & \ev{acPageEm} & \ev{acPageCm} & \gain{acPageRatio}\\
 & Larger step budget & \ev{acWideB} & \ev{acWideH} & \ev{acWideN} & \ev{acWideE} & \ev{acWideC} & \ev{acWideEm} & \ev{acWideCm} & \gain{acWideRatio}\\
 & Limited target & \ev{acTightB} & \ev{acTightH} & \ev{acTightN} & \ev{acTightE} & \ev{acTightC} & \ev{acTightEm} & \ev{acTightCm} & \gain{acTightRatio}\\
 & Fine, re-primed & \ev{acFineRB} & \ev{acFineRH} & \ev{acFineRN} & \ev{acFineRE} & \ev{acFineRC} & \ev{acFineREm} & \ev{acFineRCm} & \gain{acFineRRatio}\\
 & Fine, limited & \ev{acFineTB} & \ev{acFineTH} & \ev{acFineTN} & \ev{acFineTE} & \ev{acFineTC} & \ev{acFineTEm} & \ev{acFineTCm} & \gain{acFineTRatio}\\
\bottomrule\end{tabular*}

\end{table*}

\subsection{What the destination actually recognizes}
We set \code{enable\_prefix\_caching=True} in vLLM on one Ada GPU (TP=\ev{acTP}). HE and HC label the incoming histories. The same destination operator receives each history and query together. Time to first token (TTFT) starts before the first submission in a batch and ends when that request's token returns, including lookup, chunking and sampling. We exclude priming, tokenization, network and HTTP. Throughput divides first tokens by synchronized batch time. Requests can finish at different steps.

For history length $H$, query length $Q$ and $C$ reported cached tokens, the engine processes $H+Q-C$ rows. Coverage is $C/H$. Every participating state group must retain a usable checkpoint within the common prefix.

\paragraph{An immediate chat continuation.}
Official vLLM UVA~\cite{uva} offloads \ev{acUva}~GiB across \ev{acLayers} of \ev{acDepth} \qb{} thinker layers. To isolate arithmetic, first-turn HE and HC execute all routed slots in those layers on CPU, retaining an extra validation copy. We restore native operators before timing. This setup does not test single-copy serving or scheduling.

\qb{}'s official chat template yields \ev{acPrompt} prompt tokens followed by \ev{acGen} generated tokens. We immediately submit a \ev{acQuery}-token follow-up asking the model to reply with \emph{Example}, with no extra sample or refill. All \ev{acVisible}/\ev{acTotal} replies start with that visible word. On the native pool, history coverage rises from \ev{acCoverC}\% to \ev{acCoverE}\%, saving \ev{acHistDelta} rows per request and \ev{acChatSave}\% TTFT (Table~\ref{tab:apc}). HC also hits \ev{acOwnC} tokens on its own branch. In a separate cold-pool code control at batch \ev{acColdB}, HE and HC both miss. Each chat condition uses one batch in a fixed sequence within one process. They cannot estimate tails or assess answer quality.

\paragraph{Materialization matters.}
Raw code returns an end marker first. At $H=\ev{acDirectH}$ the last sample has no KV, leaving \ev{acDirectE} tokens in full \ev{acBlock}-token blocks. Immediate continuation gives \gain{acDirectRatio} versus \gain{acFullRatio} after priming just the complete native history. We extend recorded histories with identical text to control the fork position. Moving it later at $H=\ev{acEarlyH}$ raises HC hits from \ev{acEarlyC} to \ev{acLateC} and narrows the ratio from \gain{acEarlyRatio} to \gain{acLateRatio}.

\subsection{Matching granularity and retained state}
Default \qf{} pages align gated-linear recurrent (GDN), per-layer embedding (PLE), and attention states at \ev{acPhys} tokens. Both sources miss at all tested $H\le\ev{acZeroH}$. For resident short histories (\ev{acShortLo}--\ev{acShortHi}), enabling APC changes HE TTFT by $\ev{acSwitch}\%$ and $\ev{acSwitchBig}\%$ at batches \ev{acSwitchB} and \ev{acSwitchBigB}. The on/off comparison spans processes and cannot isolate hashing cost. Across \ev{acDefaultPairs} equal inputs in the default re-priming grid, hits agree but \ev{acFirstDiff} first tokens differ.

On the \ev{acResident}~GiB target, \ev{acRouted}~GiB of routed matrices reside on device while PLE stays on the host. At $H=\ev{acWideH}$ we raise the step budget from \ev{acSched} to \ev{acRaised} tokens and reduce KV storage from \ev{acKVDefault} to \ev{acKVWide}~MiB. Both arms finish in one step. The \gain{acWideRatio} reflects \ev{acWideRowsE} versus \ev{acWideRowsC} new rows on one controlled early-fork batch repeated \ev{acWideReps} times. With our staging backend at \ev{acLimited}~GiB, HE and HC transfer \ev{acHeG} and \ev{acHcG}~GiB of expert matrices. The \gain{acTightRatio} includes \ev{acTightSteps} HC steps versus one for HE.

With the physical page fixed, we set \code{prefix\_match\_unit} to \ev{acUnit}. Re-priming short histories yields \gain{acFineTRatio} at \ev{acLimited}~GiB and \gain{acFineRRatio} at \ev{acResident}~GiB. Immediately after decoding, only \ev{acLiveHits}/\ev{acLiveN} requests hit \ev{acUnit} (mean \ev{acLiveFine}). Finer lookup cannot create missing checkpoints. Live generation took \ev{acLiveStep} steps and all \ev{acLiveArchDiff} histories differed from the archive. These archived submissions test retention alone.
\section{Evaluation}
\label{sec:eval}
\subsection{Deployment, controls and measurement}
Our primary platform combines an RTX 5880 Ada (sm\_\ev{ada}) and Core i9-14900K. We bind \ev{paWorkers} workers within \ev{logical} logical CPUs on \ev{cores} cores. Qwen4-35B-A3B-FP8 has \ev{fpdepth} layers with \ev{fpexperts} experts each. For BF16 we use only the text thinker of Qwen3-Omni-30B-A3B-Instruct~\cite{omni}, with \ev{bfdepth} layers of \ev{bfexperts} experts each. We compare all \ev{fpvocab} and \ev{bfvocab} logit entries respectively. Default budgets are \ev{fpbudget} and \ev{bfbudget}~GiB.

\begin{table*}[t]
\caption{Greedy audit. Cap limits tokens. Early counts conventional departures before grouping changes. Verdict transitions use two-sided exact McNemar tests. Exact matches all trajectories.}
\label{tab:tasks}
\centering\small
\begin{tabular*}{\linewidth}{@{\extracolsep{\fill}}lrrrrrrrrrr@{}}
\toprule
Task & Cases & Cap & Native & Conv. & Exact & Changed & Early & Pass to fail & Fail to pass & $p$\\
\midrule
\tableinput tables/tasks.tex
\bottomrule
\end{tabular*}
\end{table*}

\paragraph{Native and hybrid paths.}
We use PyTorch \ev{torch}, Triton \ev{triton} and vLLM \code{\ev{vllm}}~\cite{vllm}. Our FP8 projection changes addressing and scheduling but retains native Tensor Core arithmetic, fused activation and GPU summation. The base eager engine keeps n-gram embeddings on the host with \ev{kv}~MiB of KV capacity. Earlier Omni tests use Transformers \ev{hf} with SDPA and stage selected experts at original indices. All inputs are text.

\paragraph{Scope by build.}
Table~\ref{tab:coverage} separates deployments. The guarded default combines HeteroMoE-style Exact, direct three-row tiles and Mechanism A. Neither BF16 deployment includes the fixed-mask cost study or guarded recovery. Across \ev{apStarts} APC runs (all returning device memory to baseline), \ev{apPass} completed and \ev{apFail} failed \qb{} runs---including a slot-mapping bug fixed before timing---were excluded.

\paragraph{Clocks.}
Dynamic GPU (D) stages unmodified weights on demand. After warmup and cache reset, online clocks include scheduling, token selection, logit capture, synchronization, waiting and drain. We exclude loading, calibration and post-run checks. Fixed decode excludes prefill. The APC clocks follow Section~\ref{sec:handoff}.

\subsection{How much of a regression suite changes?}
\label{sec:tasks}
We run native, conventional and exact \qf{} on all \ev{hen} HumanEval tasks~\cite{humaneval} and the first \ev{gsn} GSM8K tests~\cite{gsm}. Each arm greedily decodes once, retiring finished requests independently. We compare official program tests with controls and numeric answers against labels.

Both hybrids use identical joint dispatch and prices on PCIe $\times\ev{divx}$ with \ev{divhot} hot slots. The conventional arm disables fast math but uses explicit FP32 fused multiply-adds. Accumulation, activation and requantization change together. Table~\ref{tab:tasks} shows \ev{herate}\% and \ev{gsrate}\% trajectory divergence.

Of \ev{divdiff} changed trajectories, \ev{divpre} diverge before the ordered request or emission lists first differ. Internal states may still differ. Later discrepancies include prefix changes.

Of \ev{divflips} flips (\ev{divpct}\%), \ev{divdown} are regressions and \ev{divup} improvements. Conventional totals are slightly higher. Neither paired test finds a significant direction, and few discordant pairs limit power. All \ev{divtrunc} GSM8K flips involve truncation. The \ev{divmatch} mutually parseable answers agree. Exact matches all \ev{divtokens} tokens and row hashes, including native failures.

\paragraph{Final configuration.}
The guarded default covers \ev{mahe} HumanEval and \ev{magsm} selected GSM8K tasks including all \ev{madownhist} flips. These \ev{madown} cases overlap the audit. All \ev{madownrows} sampling rows including partial prefills agree (\ev{madownlogits} logits, maximum error \ev{mamismatch}). Matching inputs, \ev{madownids} emitted IDs and stops justify grade reuse with \ev{madownflips} flips.

\begin{figure*}[t]
\centering\includegraphics[width=\textwidth]{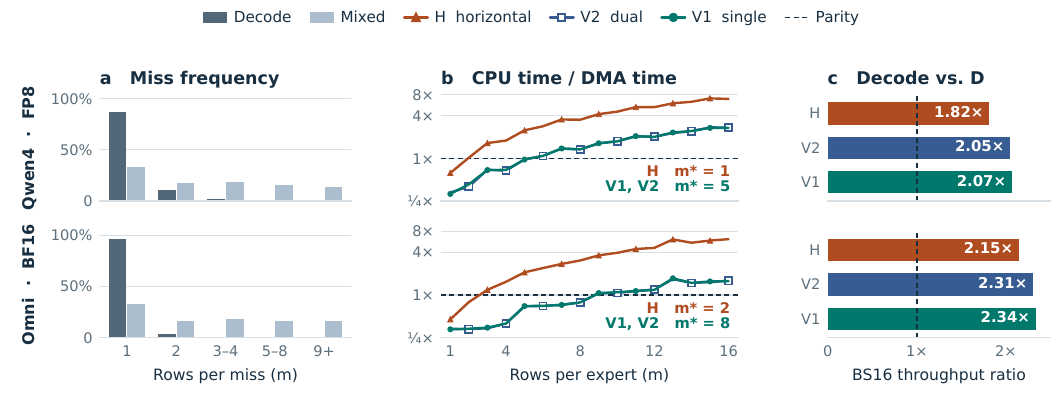}
\caption{Layout controls. (a) Demand misses at \ev{paMidfp}/\ev{paMidbf} requests/s. (b) CPU cost relative to native DMA. (c) Throughput after recalibration.}
\Description{Actual decode misses mostly have one row. Vertical execution stays below the transfer line for more multiplicities on both models and improves end-to-end throughput.}
\label{fig:crossover}
\end{figure*}

\subsection{Where does vertical execution pay?}
\paragraph{A corrected comparator.}
H is a horizontal AVX2 kernel with interleaved accumulators, weight reuse, corrected alignment and the same activation and merge contract. All arms pass dot, expert and model checks. V2 uses vertical execution with a native staging copy. V1 keeps only the packed layout.

\paragraph{Crossover.}
We vary rows $m$ per expert for \ev{paMicroK} experts, using held-out weights and seeded normal inputs with deployed quantization. Across \ev{paReps} interleaved rounds, CPU time spans submission to join. CUDA events separate DMA and unpack. The crossover $m^\star$ ends the contiguous range from unity where median CPU time beats median transfer time.

With common DMA, $m^\star$ moves from \ev{paHfp} to \ev{paVfp} for FP8 and \ev{paHbf} to \ev{paVbf} for BF16 (Figure~\ref{fig:crossover}). Charging V1's unpack shifts BF16 to \ev{paOwnbf} with \ev{paEdgeWinsbf}/\ev{paReps} wins there. In a common batch-\ev{maxbs} trace, \ev{paMonefp}\% and \ev{paMonebf}\% of misses have one consumer, favoring H's competitive range.

\paragraph{Fixed placement.}
With assignments and cache evolution fixed, H, V2 and V1 take \ev{paFreezeHfp}, \ev{paFreezeDualfp} and \ev{paFreezeVfp}~ms per FP8 step. On BF16 the respective times are \ev{paFreezeHbf}, \ev{paFreezeDualbf} and \ev{paFreezeVbf}~ms. The H-to-V2 difference includes CPU layout and vectorization. V1's summed unpack events span \ev{paUnfreezefp} and \ev{paUnfreezebf}~ms per step. Overlap prevents adding these times to the V2 step.

Recalibrating TC-Gate per arm allows different placements. In \ev{paRounds} opposite-order windows per model process, H already achieves \gain{paHorDfp} and \gain{paHorDbf} over D. V1 adds \ev{paGainfp}\% and \ev{paGainbf}\% throughput over H, reaching \gain{paDroundfp} and \gain{paDroundbf} over D. V1 minus V2 mean step time is $\ev{paGapfp}$ and $\ev{paGapbf}$~ms. FP8 differences reverse sign ($+\ev{paDualFirstfp}$ to $\ev{paDualLastfp}$~ms). The reliable gain is memory. All \ev{paRows} rows across \ev{paWindows} free windows match their references.

\subsection{Does a strong scheduler retain its throughput?}
\begin{figure*}[t]
\centering\includegraphics[width=\textwidth]{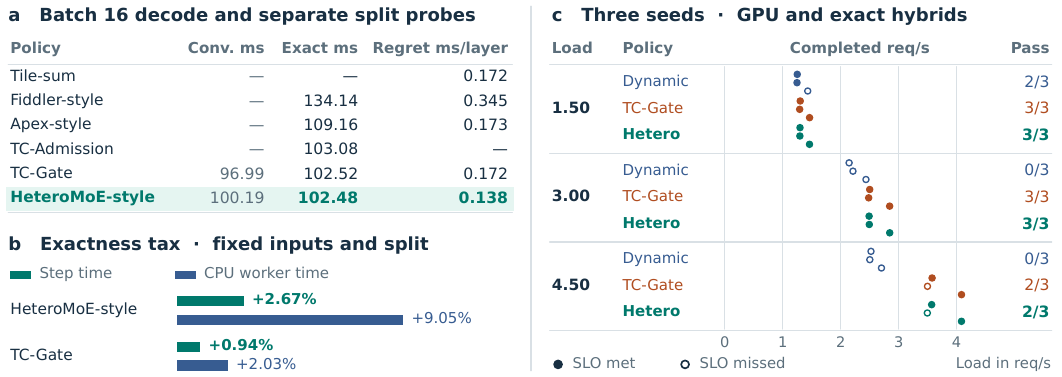}
\caption{Policy and arithmetic evaluation on \qf{} at \ev{fpbudget}~GiB. (a) Assignment proxies and separate split probes. Dashes mark unmeasured cells. (b) Exactness cost at fixed masks. (c) Completed requests/s per seed. Filled markers meet all targets.}
\Description{The minimum mean regret belongs to the fused model. Fixed-path arithmetic increases CPU worker time more than total step time. Both main hybrid policies pass two of the three heaviest trials.}
\label{fig:policy}
\end{figure*}

\paragraph{Control matrix.}
We port Fiddler's threshold, Apex's rate-based scan and HeteroMoE's fused model (Table~\ref{tab:near}). TC-Gate uses additive costs with small-call fallback. TC-Admission also prices forgone promotions and reorders candidates. Only TC-Gate and HeteroMoE-style cross both arithmetic paths (Figure~\ref{fig:policy}).

\paragraph{Split regret.}
We fit \ev{pbFit} instances and enumerate prefixes on \ev{pbDecodeLayers} decode and \ev{pbMixedLayers} mixed instances (\ev{pbChoices} candidates across both paths). Each gets \ev{pbTrials} interleaved trials at fixed routes and residency without promotion or prefetch. Regret compares the chosen median to the fastest in that prefix order. Tile-sum replaces TC-Admission here. HeteroMoE-style averages \ev{pbRegret}~ms/layer versus \ev{pbGateRegret} for TC-Gate.

\paragraph{Free generation.}
Across \ev{pbRounds} reverse-order windows of \ev{pbSteps} decode steps at batch \ev{maxbs}, HeteroMoE-style Exact takes \ev{pbHetero}~ms and TC-Gate \ev{pbGate}, within our \ev{pbTie}\% engineering margin. Against conventional \ev{pbHConv}~ms, the former adds \ev{pbFreeH}\% and retains \ev{pbRetain}\% throughput. TC-Gate adds \ev{pbFreeG}\%. Conventional HeteroMoE-style changes \ev{pbDiff}/\ev{pbRows} IDs on average with logit gap up to \ev{pbDelta}. Exact matches throughout.

\paragraph{Isolating arithmetic.}
We freeze the exact run's teacher tokens, expert inputs, scales, router weights, CPU assignments, transfers, promotions and merge order. Timing starts after input uploads. Exact arithmetic increases step time from \ev{pbFixedHC} to \ev{pbFixedHE}~ms under HeteroMoE-style and \ev{pbFixedTC} to \ev{pbFixedTE}~ms under TC-Gate (\ev{pbTaxH}\%, \ev{pbTaxG}\%). GPU overlap absorbs part of the worker cost (\ev{pbCpuH}\%, \ev{pbCpuG}\%). Individual HeteroMoE-style step premiums are \ev{pbTaxHR1}\% and \ev{pbTaxHR2}\%. Without feedback its conventional path changes only \ev{pbControlledDiff} IDs on average, with maximum logit gap \ev{pbFixedDeltaH}. Earlier static BF16 results ($\ev{bffree}\%$ free and $\ev{bfpaired}\%$ under common prefixes) still allow route changes.

\paragraph{The three-row tail.}
With \ev{pbMicroK} experts receiving three rows each, direct tiling takes \ev{pbMicroNew}~$\mu$s, splitting \ev{pbMicroOld} and padding \ev{pbMicroPad}. On a fixed TC-Gate trajectory at \ev{pbRate} requests/s, we interleave kernels in opposite orders, fixing admissions, assignments and slots. Across \ev{pbMixed} mixed steps, logical weight traversals fall \ev{pbPassSave}\% and mean time falls from \ev{pbOld} to \ev{pbNew}~ms (\ev{pbSave}\%), excluding arrival waits. Traversals need not equal DRAM reads.
\paragraph{Why keep decayed frequency?}
We simulate placement on \ev{resTraces} fixed HE traces at \ev{resBudget}~GiB (\ev{resSteps} steps, \ev{resRows} input rows, \ev{resHot} residents). Only \ev{resRare} of \ev{resEvents} pure-decode expert visits have $m>\ev{resCut}$. For static sets fitted on disjoint policy-study prompts, ranking by summed excess above $t\in\{\ev{resThresholdA},\ev{resThresholdB},\ev{resThresholdC},\ev{resThresholdD}\}$ in place of total routed rows cuts nonresident excess \ev{resLow}--\ev{resHigh}\%, yet adds up to \ev{resGiB}~GiB of demand transfers and raises summed predicted layer time \ev{resSlowLo}--\ev{resSlowHi}\% after resplitting. Replacing the dynamic score increment with excess costs \ev{resDynLo}--\ev{resDynHi}\% in the model, while a capped bonus for $m>\ev{resCut}$ saves only \ev{resBonus}\% here and \ev{resBonusBig}\% on \ev{resTracesBig} traces at \ev{resLarge}~GiB.
\begin{figure*}[t]
\centering\includegraphics[width=\textwidth]{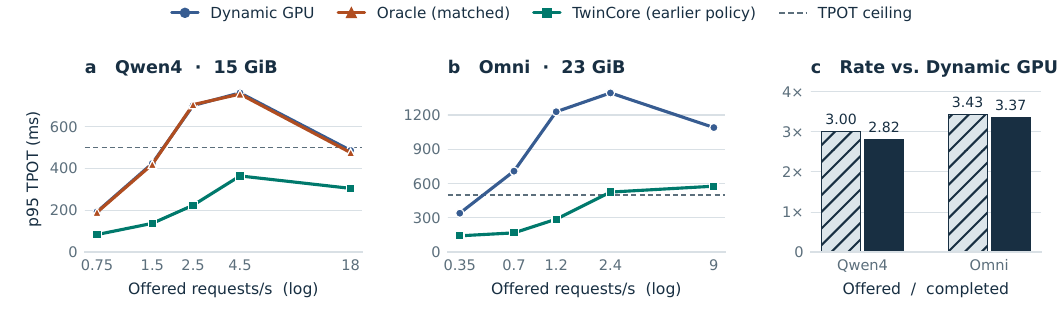}
\caption{Earlier admission-aware sweep. (a,b) p95 TPOT and its ceiling. Oracle uses Dynamic admissions on \qf{}. (c) Hybrid rates at the highest passing points relative to D. Hatched bars show offered rates and solid bars completed rates.}
\Description{At intermediate loads GPU staging exceeds the per-token latency target earlier on both models. Gains in completed rate are smaller than gains in offered rate.}
\label{fig:serve}
\end{figure*}

\subsection{What do short windows establish?}
Online arms share exponential arrival gaps. FIFO admission mixes prefill and decode up to batch \ev{maxbs}. Time to first token (TTFT) starts at scheduled arrival. Time per output token (TPOT) divides first-to-last emission time by the number of gaps. We interpolate request quantiles linearly. Short windows use \ev{nr} code, documentation and reasoning requests, forcing \ev{quota} outputs each.

A window passes if p95 TTFT is at most \ev{tt}~s, p95 TPOT at most \ev{slo}~ms and completions/s including drain reach \ev{floor}\% of realized arrivals/s, $(N-1)/a_N$ for $N$ arrivals from zero to $a_N$. We report the highest load in the contiguous passing prefix.

\begin{table*}[t]
\caption{Guarded \sys{} on \qf{}. (a) Paired changes (\%) at \ev{lvRate} requests/s, median across seeds with observed ranges in brackets. (b) Fixed first-turn histories. Retention requires matching token keys, then KV and index bytes, then recurrent state. Mean, median and p95 cover the suffix only (ms). Query is mean follow-up time (ms).}
\label{tab:long}
\centering\small
\begin{tabular*}{\linewidth}{@{\extracolsep{\fill}}lrrrr@{}}
\toprule
(a) Memory & Output tokens/s vs.\ D & p95 TPOT vs.\ D & p95 TTFT vs.\ D & p95 TPOT vs.\ HE-Conv\\
\midrule
\ev{lvBudget} GiB & $\ev{lvTok}\;[\ev{lvTokLo},\,\ev{lvTokHi}]$ & $\ev{lvTP}\;[\ev{lvTPLo},\,\ev{lvTPHi}]$ & $\ev{lvTT}$ & $\ev{lvConv}$\\
\ev{lvLarge} GiB & $\ev{lvTokBig}\;[\ev{lvTokBigLo},\,\ev{lvTokBigHi}]$ & $\ev{lvTPBig}\;[\ev{lvTPBigLo},\,\ev{lvTPBigHi}]$ & $\ev{lvTTBig}$ & $\ev{lvConvBig}$\\
\bottomrule\end{tabular*}
\par\smallskip
\begin{tabular*}{\linewidth}{@{\extracolsep{\fill}}lrrrrrrrrr@{}}
\toprule
(b) Worker & Forks & Lost blocks & Key (\%) & KV (\%) & State (\%) & Mean & Median & p95 & Query\\
\midrule
HE-Conv & \ev{kvForkC}/\ev{kvTasks} & \ev{kvLostC}/\ev{kvBlocks} & \ev{kvKeptPctC} & \ev{kvBytesPctC} & \ev{kvStatePctC} & \ev{kvMeanC} & \ev{kvP50C} & \ev{kvP95C} & \ev{kvQueryC}\\
\sys{} & \ev{kvForkE}/\ev{kvTasks} & \ev{kvLostE}/\ev{kvBlocks} & \ev{kvKeptPctE} & \ev{kvBytesPctE} & \ev{kvStatePctE} & \ev{kvMeanE} & \ev{kvP50E} & \ev{kvP95E} & \ev{kvQueryE}\\
\bottomrule\end{tabular*}

\end{table*}

\paragraph{The cutoff is sensitive.}
H and V1 pass through \ev{paPassfp} and \ev{paPassbf} requests/s on \qf{} and \qb{}. V1 gains just \ev{paCompfp}\% and \ev{paCompbf}\% in completed rate. At \ev{paHairQ} on \qf{}, V1 meets the latency bounds but drains \ev{paOver}~ms late (\ev{paHair}\%). V2 passes at \ev{paHairDual}\%.

HeteroMoE-style Exact and TC-Gate Exact pass \ev{pbTotalPass}/\ev{pbCells} windows each and \ev{pbPass}/\ev{pbSeeds} seeds at \ev{pbRate} requests/s. There the former completes \ev{pbLow}--\ev{pbHigh} requests/s (mean \ev{pbMean}) with mean p95 TPOT \ev{pbTpotDiff}~ms higher. Both miss only drain on the failing seed. Conventional paths change \ev{pbOnlineMismatch}/\ev{pbOnlineRows} IDs. All \ev{pbOnlineExactRows} exact rows including low spin match.

\paragraph{Cross-model context.}
In the earlier admission-aware sweep (Figure~\ref{fig:serve}), passing offered rates rise from \ev{base4} to \ev{ours4} on \qf{} and \ev{base3} to \ev{ours3} on \qb{} (\gain{g4} and \gain{g3}). Completed rates rise by factors of \gain{ga4} and \gain{ga3}. Raising drain to \ev{stressfloor}\% cuts \qf{}'s ratio to \gain{sens4}. All \ev{positions} positions match their respective GPU checks. Longer outputs yield no increase in the highest contiguous passing load over D.

\subsection{Variable output under open-loop arrivals}
\label{sec:long}
We rotate D, HE-Conv and guarded \sys{} across \ev{lvSeeds} Poisson arrival seeds on \ev{lvTasks} code, document and reasoning tasks, resetting caches after warmup in each fresh process. Pilots select \ev{lvLight}, \ev{lvMiddle} and \ev{lvRate} requests/s at \ev{lvBudget}~GiB. We repeat the highest load at \ev{lvLarge}~GiB. Each arm batches independently to EOS or a \ev{lvMin}--\ev{lvMax} token cap. All \ev{lvRequests} requests in \ev{lvWindows} windows finish (\ev{lvEOS} at EOS), totaling \ev{lvTokens} tokens including terminators (mean \ev{lvMean}).

\paragraph{Saturation and drain.}
At \ev{lvRate} requests/s, \ev{lvHighPass}/\ev{lvHighWindows} windows reach the \ev{lvFloor}\% drain floor. Table~\ref{tab:long}a measures saturation, so no passing-capacity multiplier follows. At \ev{lvBudget}~GiB, \ev{lvAttain}\% of \sys{} requests meet both \ev{lvTtftLimit}~s TTFT and \ev{lvTarget}~ms TPOT versus \ev{lvDLo}--\ev{lvDHi}\% for D (\ev{lvDOnlyLo}--\ev{lvDOnlyHi}\% on TPOT alone). At \ev{lvLarge}~GiB D leads in tokens/s on every seed. Live differences include grouping and stopping.

With the \ev{lvTarget}~ms p95 TPOT target, raising drain from \ev{lvFloor}\% to \ev{lvStrict}\% changes \ev{lvFlips}/\ev{lvWindows} decisions. Passes per \ev{lvCells} low-budget windows fall from \ev{lvDPass} to \ev{lvDStrict} for D, \ev{lvCPass} to \ev{lvCStrict} for HE-Conv and \ev{lvTPass} to \ev{lvTStrict} for \sys{}. Even at the earlier \ev{lvShort}~ms target, the median completed-rate ratio to D at the highest contiguous passing loads falls from \gain{lvFront} to \gain{lvFrontStrict} on the \ev{lvComparable} seeds comparable at both floors.
\begin{table*}[t]
\caption{APC disabled, identical logical cuts on \qf{}. Times in ms average task or batch medians. Savings and ratios compare fused HC with HE at the full checkpoint. Split HC runs suffix and query separately. Dashes indicate unmeasured splits.}
\label{tab:fused}
\centering\small
\begin{tabular*}{\linewidth}{@{\extracolsep{\fill}}lrrrrrrrr@{}}
\toprule
GiB & Batch & Units $\times$ reps & HC split & HC fused & HE hit & Saved (ms) & Saved (\%) & Ratio\\
\midrule
\ev{fxLGiB} & \ev{fxLB} & \ev{fxLUnits} $\times$ \ev{fxLRep} & \ev{fxLSplit} & \ev{fxLFused} & \ev{fxLHit} & \ev{fxLSaved} & \ev{fxLPct} & \gain{fxLRatio}\\
\ev{fxLBGiB} & \ev{fxLBB} & \ev{fxLBUnits} $\times$ \ev{fxLBRep} & --- & \ev{fxLBFused} & \ev{fxLBHit} & \ev{fxLBSaved} & \ev{fxLBPct} & \gain{fxLBRatio}\\
\ev{fxRGiB} & \ev{fxRB} & \ev{fxRUnits} $\times$ \ev{fxRRep} & \ev{fxRSplit} & \ev{fxRFused} & \ev{fxRHit} & \ev{fxRSaved} & \ev{fxRPct} & \gain{fxRRatio}\\
\ev{fxRBGiB} & \ev{fxRBB} & \ev{fxRBUnits} $\times$ \ev{fxRBRep} & --- & \ev{fxRBFused} & \ev{fxRBHit} & \ev{fxRBSaved} & \ev{fxRBPct} & \gain{fxRBRatio}\\
\bottomrule\end{tabular*}

\end{table*}
All \ev{lvExact} guarded windows match their own schedule-specific native GPU checks, including BF16 SHA-256 digests across \ev{lvRows} rows (\ev{lvLogits} logits, maximum error \ev{lvErr}). Windows include logit capture and exclude native verification. Including \ev{lvPilots} pilots and the prefix study, \ev{lvClean}/\ev{lvRuns} process receipts show used/free device memory deltas of \ev{lvUsed}~B/\ev{lvFree}~B.

\begin{figure*}[t]
\centering\includegraphics[width=\textwidth]{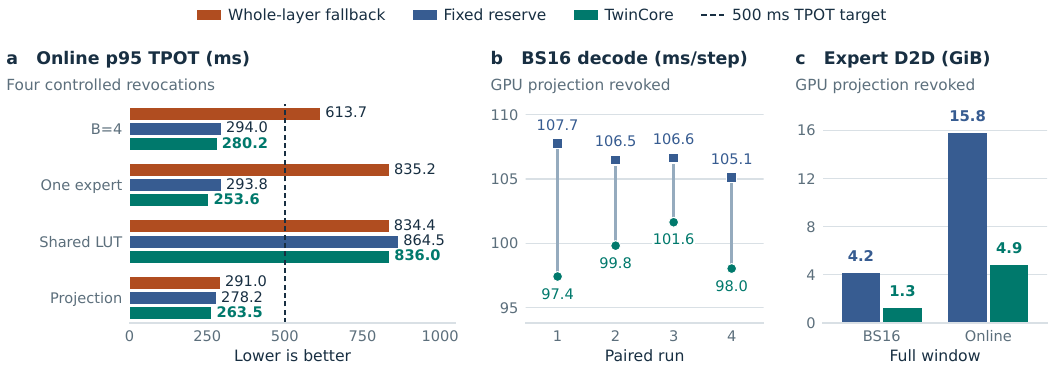}
\caption{Recovery on \qf{}. (a) p95 TPOT at \ev{maonlineq} requests/s. (b) Paired decode with projection revoked. (c) Main-window device copies for conflicts, resident reuse and promotions.}
\Description{Local repairs keep output-token latency below target for tile and expert revocations. A shared LUT failure forces a slower path. On-demand recovery wins each paired decode comparison against a permanent reserve.}
\label{fig:recovery}
\end{figure*}

\subsection{How much does a fixed prefix cut save?}
\label{sec:prefix}
At \ev{lvBudget}~GiB we use \ev{kvTasks} tasks disjoint from the online set in \ev{kvBatches} matched batches of \ev{kvBatch}. Each generates \ev{kvBudget} tokens even past EOS to fix the first-turn schedule (\ev{kvTokens} tokens per arm). One final input materializes the last KV entry. \sys{} matches native SHA-256 digests over \ev{kvLogits} logits with maximum error \ev{kvMax}. Truncating recorded histories at first EOS leaves \ev{kvEosForkC}/\ev{kvTasks} HE-Conv forks and \ev{kvEosForkE} for \sys{}. This post-hoc cut changes no timings.

A destination holding the native history reuses whole \ev{kvBlock}-token keys up to the first difference (Table~\ref{tab:long}b). HE-Conv retains \ev{kvKeptC} of \ev{kvBlocks} blocks, losing \ev{kvLostPctC}\%. Its KV and index bytes already differ at the prompt boundary on every task. \sys{} retains \ev{kvKeptE} blocks with identical NVFP4 KV, indices and GDN/PLE state.

Block alignment adds \ev{kvAlignC} to \ev{kvInvalidC} lost positions. Recomputing \ev{kvSuffixC} tokens represents \ev{kvPayload}~MiB of KV and indices. With APC off we restore the last common checkpoint on a separate branch and time suffix and query independently (\ev{kvTimings} pairs, median of \ev{kvRepeat} repeats per task). The HC suffix alone averages \ev{kvMeanC}~ms. HE skips it.

\paragraph{Removing the extra step.}
We repeat the same cuts with a reset hot set and fuse suffix and query (Table~\ref{tab:fused}). Timing excludes admission, checkpoint restoration and initialization. The earlier run allowed the hot set to evolve, so we compare only within the reset protocol. At \ev{fxLGiB}~GiB and batch \ev{fxLB}, fusion alone saves \ev{fxLDelta}~ms and \ev{fxLBytes}~GiB of staged expert weights including prefetch. Transfers overlap computation. HE still saves \ev{fxLSaved}~ms over fused HC.

With experts resident, the single-request gap falls to \ev{fxRSaved}~ms even as mean input rows drop from \ev{fxRRowsC} to \ev{fxRRowsE}. This is consistent with a weight-read floor, though timing alone cannot isolate bandwidth. The gap grows to \ev{fxRBSaved}~ms at batch \ev{fxRBB}. Splitting versus fusing HC changes the first token on the same \ev{fxLFirst}/\ev{fxTasks} tasks at both budgets. These savings require an available checkpoint.

\begin{table*}[t]
\caption{GPU board and package energy per decode step or completed request (J) for D and the earlier hybrid (TC). Percentages compare combined energy before and after ambient subtraction.}
\label{tab:energy}
\centering\small
\begin{tabular*}{\linewidth}{@{\extracolsep{\fill}}llrrrrrrrr@{}}
\toprule
Model & Window & D GPU & D pkg & TC GPU & TC pkg & D sum & TC sum & Raw (\%) & Adjusted (\%)\\
\midrule
\tableinput tables/energy.tex
\bottomrule
\end{tabular*}
\end{table*}

\subsection{When is staging a better choice?}
On \qf{} at \ev{fpbig}~GiB, batch \ev{midbs}, V1 in the layout study reaches only \gain{paReverse} versus D. An earlier admission-aware window gave \gain{reversefp} with \ev{hit0}\% effective hits in D. A separate HeteroMoE-style check reaches \gain{pbHighRatio} on this configuration. The earlier singleton \qb{} results are \gain{reversebf23} at \ev{bfbudget}~GiB and \gain{reversebf} at \ev{bfbig}~GiB, with \ev{hit4}\% and \ev{hit1}\% hits. Fewer transfers remain to eliminate, and control and unpack costs can dominate.

An FP8 Oracle predicts all \ev{eligible} eligible next-layer misses at batch \ev{maxbs}. The first layer still stages on demand. Across \ev{nrounds} paired restarts the earlier hybrid achieves median \gain{oracleratio} over this Oracle and \gain{fpratio} over D. Its paired BF16 ratio over D is \gain{bfratio}. Perfect information still consumes link bandwidth. This control isolates the opportunity to avoid transfers.

\begin{figure*}[t]
\centering\includegraphics[width=\textwidth]{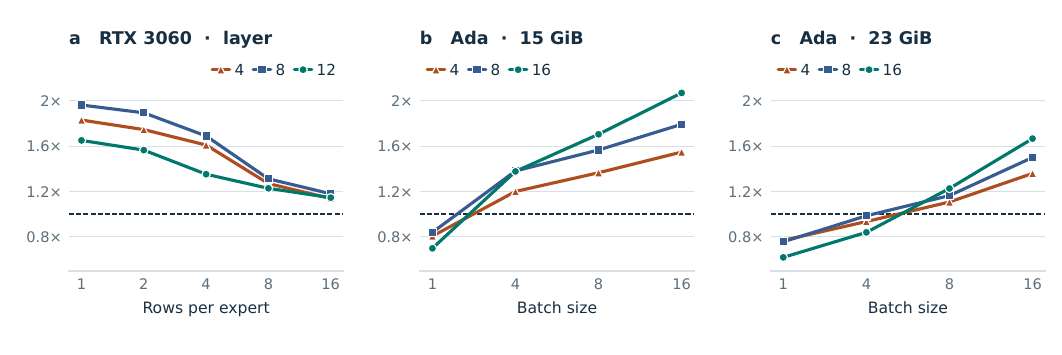}
\caption{Sensitivity to worker count relative to static staging. The consumer GPU executes a single BF16 layer with fixed routes. The Ada panels show the earlier full FP8 model with a static scheduler.}
\Description{Changing the host thread count alters the range of workloads for which hybrid execution beats staging.}
\label{fig:port}
\end{figure*}

\paragraph{Public backends.}
Earlier cohorts use \ev{phys} physical cores per arm and include prefill. At batch \ev{maxbs} the hybrid reaches \gain{uvaspeed} over official \qf{} vLLM UVA~\cite{uva} (\gain{cohort4} over D). UVA matches native bytes. On \qb{} the gain is \gain{ktspeed} over KT-Kernel \ev{ktversion}~\cite{kt,avx} and \gain{cohort3} over D. The KT integration includes CPUInfer, a fixed hot set, adapter and partial-sum merge. After correcting a failed hot-only mask, \ev{ktmatch}/\ev{kttotal} IDs match. This comparison cannot rank the full KTransformers server.

\subsection{Can the runtime reject the right work?}
\paragraph{Real operator changes.}
Splitting the vLLM projection's \ev{mabkref}-wide reduction tile into \ev{mabk}-wide tiles changes all \ev{mabkcalls} merged results at $n=\ev{manlo},\ev{manmid},\ev{manhi}$ and two densities. The gate rejects all \ev{mabkbad}. At $n=\ev{manmid}$, perturbing one prefill layer changes \ev{maedgemid}/\ev{maedgeelements} subsequent logits in unguarded free generation. Native recovery prevents that drift. Separately, \ev{macross} cross-block moves produced no difference in \ev{mapermute} calls. We conservatively reject that unqualified map too.

\paragraph{Dense negative controls.}
Among \ev{madense} synthetic cuBLAS BF16 calls, \ev{magemvbad}/\ev{magemv} GEMV and \ev{masplitbad}/\ev{masplit} split reductions differ from single-chain accumulation. We reject the entire operator family, including \ev{madensebad} mismatches and \ev{madenseok} agreements. A historical single-pass shape whitelist leaked \ev{mahistbad}/\ev{mahistpass} accepted settings on later inputs. On this grid the prespecified round leaked \ev{maleak0}/\ev{mawl0}. Rotating calibration gave \ev{maleak1}/\ev{mawl1} and \ev{maleak2}/\ev{mawl2}. Settings repeat across rounds.

\paragraph{Revocations.}
We compare \ev{maarms} arms. Whole-layer fallback and fixed reserve share our native recovery. The reserve also shares local repairs. Other controls use no guard or a one-pass whitelist. Each of \ev{mamatrix} cells runs once with \ev{mabsprefill}-token prompts and \ev{mabssteps} decode steps or one arrival trace. Persistent injections halve the last row's weight on revoked tiles or the last CPU candidate per layer, perturb the LUT or revoke layer \ev{malayer}'s projection. Production frequencies are unknown.

The guarded default matches native bytes across \ev{mawindows} primary windows, \ev{marows} rows and \ev{malogits} logits. All \ev{maprotected} cells using the protected alternatives also match. Without a fault, checking adds \ev{maover}\% to aggregate decode time across \ev{mapairs} pairs (individual differences $\ev{maoverlo}\%$ to $+\ev{maoverhi}\%$) and \ev{maoveronline}\% to one online window. Only the lookup itself has constant cost.

\paragraph{Locality of repair.}
Retiling \ev{maretiles} online blocks preserves \ev{matileret}\% of proposed CPU visits. Compared with whole-layer fallback, p95 TPOT falls from \ev{matileold} to \ev{matilenew}~ms (\ev{matileg}\%). Redirecting \ev{maisolated} individual experts retains \ev{maexpertret}\% and reduces p95 TPOT from \ev{maexpertold} to \ev{maexpertnew}~ms (\ev{maexpertg}\%). Retention divides actual CPU visits by that arm's own proposals. A shared LUT failure removes the entire CPU option, raising p95 TPOT to \ev{maluttp}~ms despite byte agreement (Figure~\ref{fig:recovery}).

\paragraph{Recovery under the cap.}
When all \ev{mastressids} original IDs are forced active, \ev{mastress} conflicts have exactly \ev{mastressfree} outside destinations. Independent device readback verifies that all \ev{mah} hot matrices retain their identities and bytes. Peak sampled use in the low-budget recovery study is \ev{mapeak}~GiB. Conflict-copy events average \ev{mamovebs} and \ev{mamoveon}~$\mu$s over \ev{mabsn} fixed and \ev{maonn} online recoveries, including empty moves. This excludes the freeze, hit copies, host transfers and native call. The extra device matrix backup occupies \ev{mabackup}~B.

Under projection revocation, \sys{} wins \ev{mawins}/\ev{mapairs} paired decode comparisons against reservation (\ev{mabsfixed} to \ev{mabsms}~ms, down \ev{mabswin}\%). Online elapsed time falls only \ev{maelapsed}\%. At \ev{magputp}~ms, p95 TPOT falls \ev{mafixedg}\% versus fixed and \ev{magputpot}\% versus whole-layer fallback. The effects include changed cache histories.

\subsection{Energy depends on the arrival process}
Table~\ref{tab:energy} sums synchronized NVML board and RAPL package-\ev{packageid} counters. The package includes cores. External DRAM, off-package regulation, cooling, and PSU losses are excluded, while a host RabbitMQ service remained active; we average initial and final \ev{envsec}~s ambient readings (\ev{envpre}, \ev{envpost}~W) for sensitivity.

In opposite-order batch-\ev{maxbs} pairs, combined energy per step falls \ev{efRaw}\% on \qf{} and \ev{ebRaw}\% on \qb{} (\ev{efAdj}\% and \ev{ebAdj}\% after ambient subtraction). Online, increased package energy outweighs lower GPU energy, raising joules/request by \ev{eloRaw}--\ev{ehiRaw}\%. At \ev{ehiLoad} \qb{} requests/s, p95 TPOT drops from \ev{ehiBase} to \ev{ehiTime}~ms (\gain{ehiRatio}). Online points use one pair each, D first, leaving potential drift.

Setting \code{GOMP\_SPINCOUNT} to \ev{pbSpinOff}~\cite{gomp} shifts TC-Gate from \ev{pbSpinBase} to \ev{pbSpinLow}~J/request at \ev{pbLower}~\qf{} requests/s, still above D's \ev{pbSpinD}. Low spin misses drain at \ev{pbRate} requests/s.

\section{Discussion and limitations}
\label{sec:limits}
\paragraph{Healthy operation versus recovery.}
At \ev{lvLarge}~GiB, Mechanism A handled \ev{lvCalls} expert-layer calls with \ev{lvEvac} evacuations. Its \ev{lvSlots} slots exceed the fault path's \ev{lvLimit}-entry marker array. Native verification uses a separate branch. Forced evacuation beyond the array bound is untested and unsafe to assume from Equation~\ref{eq:space}.

\paragraph{Portability.}
A fixed-route BF16 layer on an RTX 3060 (sm\_\ev{sm}) achieves \gain{edgespeed} over staging at one row per expert and \ev{edgent} threads (Figure~\ref{fig:port}). It uses converted \qf{} first-layer weights, a separate activation table and both host layouts.

\paragraph{Residual numerical risk.}
The slot proof is structural. Arithmetic qualification samples operands and cannot detect arbitrary bit flips or silent kernel drift. For this \qf{} build we would exclude visible lengths at or above \ev{qsEdge} from whole-model qualification. This proposed attention guard is outside the implemented expert gate. Shorter unseen inputs still require testing.

A deployment pipeline could check witnesses on each build, then compare sampled logits on a separate native worker and quarantine mismatched plans. This would require spare resources and could miss rare drift.

\paragraph{Scope of the evidence.}
Fixed tasks and finite loads cannot establish queue stability. Recovery uses one arrival seed. Extended histories are controlled inputs. APC trials measure neither natural fork rates nor sustained capacity under eviction. There is no remote KV transport or HTTP in these measurements. Sampling can miss memory peaks. Archived digests cannot reconstruct discarded logits.

\section{Conclusion}
\sys{} matches deployed GPU logits bit-for-bit at serving speed via vertical AVX2 exact kernels, one shared host layout, and bounded in-place GPU recovery. On FP8 \qf{} at batch~\ev{maxbs}, it reaches \ev{pbTPS}~tok/s (\gain{pbSpeed} over GPU staging, retaining \ev{pbRetain}\% of conventional hybrid throughput) and achieves \gain{acChatRatio} first-token throughput on shared-pool vLLM \qb{} chat. Because short default \qf{} histories miss the \ev{acPhys}-token page, fused resident queries leave \ev{fxRSaved}~ms, and sparse attention can vary at \ev{qsEdge} tokens, deployments should qualify reference determinism and cache granularity before relying on cross-tier reuse.

\ifdefined\balance\balance\fi
\bibliographystyle{ACM-Reference-Format}
\begingroup
\raggedright
\makeatletter
\interlinepenalty=\@M
\makeatother
\bibliography{references}


\begin{thebibliography}{58}


\ifx \showCODEN    \undefined \def \showCODEN     #1{\unskip}     \fi
\ifx \showISBNx    \undefined \def \showISBNx     #1{\unskip}     \fi
\ifx \showISBNxiii \undefined \def \showISBNxiii  #1{\unskip}     \fi
\ifx \showISSN     \undefined \def \showISSN      #1{\unskip}     \fi
\ifx \showLCCN     \undefined \def \showLCCN      #1{\unskip}     \fi
\ifx \shownote     \undefined \def \shownote      #1{#1}          \fi
\ifx \showarticletitle \undefined \def \showarticletitle #1{#1}   \fi
\ifx \showURL      \undefined \def \showURL       {\relax}        \fi
\providecommand\bibfield[2]{#2}
\providecommand\bibinfo[2]{#2}
\providecommand\natexlab[1]{#1}
\providecommand\showeprint[2][]{arXiv:#2}
\makeatletter
\@ifundefined{NAT@parse@date}{}{\let\NAT@parse@date@orig\NAT@parse@date}
\@ifundefined{NAT@parse@date}{}{\def\NAT@parse@date#1#2#3#4#5#6@@{\NAT@parse@date@orig#1#2#3#4#5#6@@\def\NAT@tempyear{0000}\def\NAT@tempexlab{{?}}\ifx\NAT@year\NAT@tempyear\ifx\NAT@exlab\NAT@tempexlab\def\NAT@date{[n.\,d.]}\else\edef\NAT@date{[n.\,d.]\NAT@exlab}\fi\fi}}
\makeatother

\bibitem[Awad et~al\mbox{.}(2021)]%
        {raker}
\bibfield{author}{\bibinfo{person}{Omar~Mohamed Awad}, \bibinfo{person}{Mostafa
  Mahmoud}, \bibinfo{person}{Isak Edo}, \bibinfo{person}{Ali~Hadi Zadeh},
  \bibinfo{person}{Ciaran Bannon}, \bibinfo{person}{Anand Jayarajan},
  \bibinfo{person}{Gennady Pekhimenko}, {and} \bibinfo{person}{Andreas
  Moshovos}.} \bibinfo{year}{2021}\natexlab{}.
\newblock \showarticletitle{{FPRaker: A Processing Element For Accelerating
  Neural Network Training}}. In \bibinfo{booktitle}{\emph{MICRO-54: 54th Annual
  IEEE/ACM International Symposium on Microarchitecture}}.
  \bibinfo{publisher}{ACM}, \bibinfo{address}{New York, NY, USA},
  \bibinfo{pages}{857--869}.
\newblock
\href{https://doi.org/10.1145/3466752.3480106}{doi:\nolinkurl{10.1145/3466752.3480106}}


\bibitem[Badash et~al\mbox{.}(2026)]%
        {hawk}
\bibfield{author}{\bibinfo{person}{Erez Badash}, \bibinfo{person}{Dan Boneh},
  \bibinfo{person}{Ilan Komargodski}, {and} \bibinfo{person}{Megha
  Srivastava}.} \bibinfo{year}{2026}\natexlab{}.
\newblock \bibinfo{title}{{Hawkeye: Reproducing GPU-Level Non-Determinism}}.
\newblock \bibinfo{howpublished}{Proceedings of Machine Learning and Systems,
  Vol. 8, 1830--1842}.
\newblock
\urldef\tempurl%
\url{https://proceedings.mlsys.org/paper_files/paper/2026/hash/e217c271a57c365a246b0ad39e668ba8-Abstract-Conference.html}
\showURL{%
\tempurl}


\bibitem[{bxchange}(2026)]%
        {marlin}
\bibfield{author}{\bibinfo{person}{{bxchange}}.}
  \bibinfo{year}{2026}\natexlab{}.
\newblock \bibinfo{title}{{Marlin MoE output depends on equivalent
  within-expert token ordering}}.
\newblock \bibinfo{howpublished}{vLLM issue \#52525}.
\newblock
\urldef\tempurl%
\url{https://github.com/vllm-project/vllm/issues/52525}
\showURL{%
\tempurl}


\bibitem[Cankaya(2026)]%
        {verify}
\bibfield{author}{\bibinfo{person}{Naci Cankaya}.}
  \bibinfo{year}{2026}\natexlab{}.
\newblock \bibinfo{title}{{Bit-Exact AI Inference Verification Without
  Performance Tradeoffs}}.
\newblock \bibinfo{howpublished}{ICML 2026 TAIGR Workshop}.
\newblock
\urldef\tempurl%
\url{https://arxiv.org/abs/2606.00279v2}
\showURL{%
\tempurl}


\bibitem[Chen et~al\mbox{.}(2025)]%
        {spmoe}
\bibfield{author}{\bibinfo{person}{Liangkun Chen}, \bibinfo{person}{Zijian
  Wen}, \bibinfo{person}{Tian Wu}, \bibinfo{person}{Chuan Wu},
  \bibinfo{person}{Ennan Zhai}, \bibinfo{person}{Xu Chen}, {and}
  \bibinfo{person}{Xiaoxi Zhang}.} \bibinfo{year}{2025}\natexlab{}.
\newblock \bibinfo{title}{{SP-MoE: Speculative Decoding and Prefetching for
  Accelerating MoE-based Model Inference}}.
\newblock \bibinfo{howpublished}{arXiv preprint}.
\newblock
\urldef\tempurl%
\url{https://arxiv.org/abs/2510.10302v3}
\showURL{%
\tempurl}


\bibitem[Chen(2026)]%
        {intconf}
\bibfield{author}{\bibinfo{person}{Teng-Ruei Chen}.}
  \bibinfo{year}{2026}\natexlab{}.
\newblock \bibinfo{title}{{Deterministic LLM Inference Across GPU Kernels:
  Power-of-Two INT8 Quantization Scales and the Limits of Tolerance-Based
  Conformance}}.
\newblock \bibinfo{howpublished}{arXiv preprint}.
\newblock
\urldef\tempurl%
\url{https://arxiv.org/abs/2609.00363v1}
\showURL{%
\tempurl}


\bibitem[Ding and Qin(2026)]%
        {mmaemu}
\bibfield{author}{\bibinfo{person}{Xun Ding} {and} \bibinfo{person}{Ziyuan
  Qin}.} \bibinfo{year}{2026}\natexlab{}.
\newblock \bibinfo{title}{{mmaemu: bit-accurate emulation of NVIDIA tensor-core
  FP8 GEMM numerics}}.
\newblock \bibinfo{howpublished}{Software}.
\newblock
\href{https://doi.org/10.5281/zenodo.23440102}{doi:\nolinkurl{10.5281/zenodo.23440102}}


\bibitem[Du et~al\mbox{.}(2026)]%
        {dualcol}
\bibfield{author}{\bibinfo{person}{Guancheng Du}, \bibinfo{person}{Qize Yang},
  \bibinfo{person}{Yuqing Yang}, \bibinfo{person}{Fangcheng Tang}, {and}
  \bibinfo{person}{Jie Hu}.} \bibinfo{year}{2026}\natexlab{}.
\newblock \bibinfo{title}{{Dual-Column Tensor Parallelism for MoE Inference}}.
\newblock \bibinfo{howpublished}{arXiv preprint}.
\newblock
\urldef\tempurl%
\url{https://arxiv.org/abs/2612.16928v1}
\showURL{%
\tempurl}


\bibitem[{GNU Project}(2026)]%
        {gomp}
\bibfield{author}{\bibinfo{person}{{GNU Project}}.}
  \bibinfo{year}{2026}\natexlab{}.
\newblock \bibinfo{title}{{GOMP\_SPINCOUNT. Set the busy-wait spin count}}.
\newblock \bibinfo{howpublished}{GNU libgomp reference, December 2026}.
\newblock
\urldef\tempurl%
\url{https://gcc.gnu.org/onlinedocs/libgomp/GOMP_005fSPINCOUNT.html}
\showURL{%
\tempurl}


\bibitem[Gond et~al\mbox{.}(2026)]%
        {llmforty}
\bibfield{author}{\bibinfo{person}{Raja Gond}, \bibinfo{person}{Aditya~K
  Kamath}, \bibinfo{person}{Ramachandran Ramjee}, {and} \bibinfo{person}{Ashish
  Panwar}.} \bibinfo{year}{2026}\natexlab{}.
\newblock \showarticletitle{{LLM-42: Enabling Determinism in LLM Inference with
  Verified Speculation}}. In \bibinfo{booktitle}{\emph{Proceedings of the ACM
  SIGOPS 32nd Symposium on Operating Systems Principles}}.
  \bibinfo{publisher}{ACM}, \bibinfo{address}{New York, NY, USA},
  \bibinfo{pages}{916--931}.
\newblock
\href{https://doi.org/10.1145/3830418.3843901}{doi:\nolinkurl{10.1145/3830418.3843901}}


\bibitem[{Google LLC}(2026)]%
        {xnn}
\bibfield{author}{\bibinfo{person}{{Google LLC}}.}
  \bibinfo{year}{2026}\natexlab{}.
\newblock \bibinfo{title}{{XNNPACK. AVX broadcast GEMM for six rows and eight
  channels}}.
\newblock \bibinfo{howpublished}{GitHub source}.
\newblock
\urldef\tempurl%
\url{https://github.com/google/XNNPACK/blob/b95da6a0a13d03b050c1b481b6bd34189b8d5d48/src/f32-gemm/gen/f32-gemm-6x8-minmax-avx-broadcast.c}
\showURL{%
\tempurl}


\bibitem[Gu et~al\mbox{.}(2026)]%
        {iso}
\bibfield{author}{\bibinfo{person}{Hang Gu}, \bibinfo{person}{Teng Wang},
  \bibinfo{person}{Zhendong Zheng}, \bibinfo{person}{Qianyu Cheng},
  \bibinfo{person}{Wenqi Lou}, \bibinfo{person}{Lei Gong}, \bibinfo{person}{Xi
  Li}, {and} \bibinfo{person}{Xuehai Zhou}.} \bibinfo{year}{2026}\natexlab{}.
\newblock \bibinfo{title}{{IsoMoE: Placement-Invariant Hybrid CPU-GPU MoE
  Inference with Lossless 12-bit Experts}}.
\newblock \bibinfo{howpublished}{arXiv preprint}.
\newblock
\urldef\tempurl%
\url{https://arxiv.org/abs/2611.27604v1}
\showURL{%
\tempurl}


\bibitem[{hyukudan}(2026)]%
        {tier}
\bibfield{author}{\bibinfo{person}{{hyukudan}}.}
  \bibinfo{year}{2026}\natexlab{}.
\newblock \bibinfo{title}{{tierstream}}.
\newblock \bibinfo{howpublished}{GitHub repository, December 2026}.
\newblock
\urldef\tempurl%
\url{https://github.com/hyukudan/tierstream}
\showURL{%
\tempurl}


\bibitem[Kakolyris et~al\mbox{.}(2025)]%
        {throttle}
\bibfield{author}{\bibinfo{person}{Andreas~Kosmas Kakolyris},
  \bibinfo{person}{Dimosthenis Masouros}, \bibinfo{person}{Petros Vavaroutsos},
  \bibinfo{person}{Sotirios Xydis}, {and} \bibinfo{person}{Dimitrios Soudris}.}
  \bibinfo{year}{2025}\natexlab{}.
\newblock \showarticletitle{{throttLL'eM: Predictive GPU Throttling for Energy
  Efficient LLM Inference Serving}}. In \bibinfo{booktitle}{\emph{2025 IEEE
  International Symposium on High Performance Computer Architecture (HPCA)}}.
  \bibinfo{publisher}{IEEE}, \bibinfo{address}{Las Vegas, NV, USA},
  \bibinfo{pages}{1363--1378}.
\newblock
\href{https://doi.org/10.1109/HPCA61900.2025.00103}{doi:\nolinkurl{10.1109/HPCA61900.2025.00103}}


\bibitem[Kamahori et~al\mbox{.}(2025)]%
        {fiddler}
\bibfield{author}{\bibinfo{person}{Keisuke Kamahori}, \bibinfo{person}{Tian
  Tang}, \bibinfo{person}{Yile Gu}, \bibinfo{person}{Kan Zhu}, {and}
  \bibinfo{person}{Baris Kasikci}.} \bibinfo{year}{2025}\natexlab{}.
\newblock \bibinfo{title}{{Fiddler: CPU-GPU Orchestration for Fast Inference of
  Mixture-of-Experts Models}}.
\newblock \bibinfo{howpublished}{International Conference on Learning
  Representations (ICLR)}.
\newblock
\urldef\tempurl%
\url{https://proceedings.iclr.cc/paper_files/paper/2025/file/8cd1ce03ea58b3d7dfd809e4d42f08ea-Paper-Conference.pdf}
\showURL{%
\tempurl}


\bibitem[Khattak and Mikaitis(2026)]%
        {accurate}
\bibfield{author}{\bibinfo{person}{Faizan Khattak} {and}
  \bibinfo{person}{Mantas Mikaitis}.} \bibinfo{year}{2026}\natexlab{}.
\newblock \showarticletitle{{Accurate Models of NVIDIA Tensor Cores}}.
\newblock \bibinfo{journal}{\emph{ACM Transactions on Architecture and Code
  Optimization}} \bibinfo{volume}{23}, \bibinfo{number}{3}
  (\bibinfo{year}{2026}), \bibinfo{pages}{1--25}.
\newblock
\href{https://doi.org/10.1145/3830409}{doi:\nolinkurl{10.1145/3830409}}


\bibitem[Kim et~al\mbox{.}(2026)]%
        {vamp}
\bibfield{author}{\bibinfo{person}{Jinpyo Kim}, \bibinfo{person}{Mingi Kwon},
  \bibinfo{person}{Younghoon Min}, \bibinfo{person}{Jongryool Kim}, {and}
  \bibinfo{person}{Jishen Zhao}.} \bibinfo{year}{2026}\natexlab{}.
\newblock \bibinfo{title}{{Dynamic HBM Repartitioning for Multi-Turn MoE
  Serving}}.
\newblock \bibinfo{howpublished}{arXiv preprint}.
\newblock
\urldef\tempurl%
\url{https://arxiv.org/abs/2609.13537v1}
\showURL{%
\tempurl}


\bibitem[{Krasis contributors}(2026)]%
        {krasis}
\bibfield{author}{\bibinfo{person}{{Krasis contributors}}.}
  \bibinfo{year}{2026}\natexlab{}.
\newblock \bibinfo{title}{{Krasis Benchmark Results}}.
\newblock \bibinfo{howpublished}{GitHub benchmarks}.
\newblock
\urldef\tempurl%
\url{https://github.com/brontoguana/krasis/blob/c88f05cd32af58a5189058ce593ce544e83b4977/benchmarks/BENCHMARKS.md}
\showURL{%
\tempurl}


\bibitem[{KTransformers contributors}(2026a)]%
        {kt}
\bibfield{author}{\bibinfo{person}{{KTransformers contributors}}.}
  \bibinfo{year}{2026}\natexlab{a}.
\newblock \bibinfo{title}{{KT-Kernel 0.7.2}}.
\newblock \bibinfo{howpublished}{Python Package Index}.
\newblock
\urldef\tempurl%
\url{https://pypi.org/project/kt-kernel/0.7.2/}
\showURL{%
\tempurl}


\bibitem[{KTransformers contributors}(2026b)]%
        {avx}
\bibfield{author}{\bibinfo{person}{{KTransformers contributors}}.}
  \bibinfo{year}{2026}\natexlab{b}.
\newblock \bibinfo{title}{{Running KTransformers on AVX2 CPUs}}.
\newblock \bibinfo{howpublished}{Implementation guide, December 2026}.
\newblock
\urldef\tempurl%
\url{https://raw.githubusercontent.com/kvcache-ai/ktransformers/main/doc/en/kt-kernel/AVX2-Tutorial.md}
\showURL{%
\tempurl}


\bibitem[Kwon et~al\mbox{.}(2023)]%
        {vllm}
\bibfield{author}{\bibinfo{person}{Woosuk Kwon}, \bibinfo{person}{Zhuohan Li},
  \bibinfo{person}{Siyuan Zhuang}, \bibinfo{person}{Ying Sheng},
  \bibinfo{person}{Lianmin Zheng}, \bibinfo{person}{Cody~Hao Yu},
  \bibinfo{person}{Joseph Gonzalez}, \bibinfo{person}{Hao Zhang}, {and}
  \bibinfo{person}{Ion Stoica}.} \bibinfo{year}{2023}\natexlab{}.
\newblock \showarticletitle{{Efficient Memory Management for Large Language
  Model Serving with PagedAttention}}. In \bibinfo{booktitle}{\emph{Proceedings
  of the 29th Symposium on Operating Systems Principles}}.
  \bibinfo{publisher}{ACM}, \bibinfo{address}{New York, NY, USA},
  \bibinfo{pages}{611--626}.
\newblock
\href{https://doi.org/10.1145/3600006.3613165}{doi:\nolinkurl{10.1145/3600006.3613165}}


\bibitem[Liu et~al\mbox{.}(2026)]%
        {green}
\bibfield{author}{\bibinfo{person}{Qunyou Liu}, \bibinfo{person}{Darong Huang},
  \bibinfo{person}{Marina Zapater}, {and} \bibinfo{person}{David Atienza}.}
  \bibinfo{year}{2026}\natexlab{}.
\newblock \showarticletitle{{GreenLLM: SLO-Aware Dynamic Frequency Scaling for
  Energy-Efficient LLM Serving}}. In \bibinfo{booktitle}{\emph{Proceedings of
  the 63rd ACM/IEEE Design Automation Conference}}. \bibinfo{publisher}{ACM},
  \bibinfo{address}{New York, NY, USA}, \bibinfo{pages}{1--7}.
\newblock
\href{https://doi.org/10.1145/3770743.3804074}{doi:\nolinkurl{10.1145/3770743.3804074}}


\bibitem[Lv et~al\mbox{.}(2026)]%
        {apex}
\bibfield{author}{\bibinfo{person}{Wenhui Lv}, \bibinfo{person}{Yunming Liao},
  \bibinfo{person}{Hongli Xu}, \bibinfo{person}{Yang Xu}, {and}
  \bibinfo{person}{Junhao Cheng}.} \bibinfo{year}{2026}\natexlab{}.
\newblock \bibinfo{title}{{Efficient CPU-GPU collaborative MoE inference via
  Adaptive Expert Assignment}}.
\newblock \bibinfo{howpublished}{arXiv preprint}.
\newblock
\urldef\tempurl%
\url{https://arxiv.org/abs/2610.23006v1}
\showURL{%
\tempurl}


\bibitem[Mao(2026)]%
        {bitexact}
\bibfield{author}{\bibinfo{person}{Yu Mao}.} \bibinfo{year}{2026}\natexlab{}.
\newblock \bibinfo{title}{{BitExact LLM: Cross-Hardware Bit-Identical BF16
  Inference with Cryptographic Execution Receipts}}.
\newblock \bibinfo{howpublished}{arXiv preprint}.
\newblock
\urldef\tempurl%
\url{https://arxiv.org/abs/2612.14014v1}
\showURL{%
\tempurl}


\bibitem[{Microsoft}(2026a)]%
        {mmasim}
\bibfield{author}{\bibinfo{person}{{Microsoft}}.}
  \bibinfo{year}{2026}\natexlab{a}.
\newblock \bibinfo{title}{{MMA-Sim. Bit-accurate modeling of GPU matrix
  multiply-accumulate units}}.
\newblock \bibinfo{howpublished}{GitHub source}.
\newblock
\urldef\tempurl%
\url{https://github.com/microsoft/MMA-Sim/tree/b953d7401f7c00a4ad01fedaaeed033734c11fff}
\showURL{%
\tempurl}


\bibitem[{Microsoft}(2026b)]%
        {ort}
\bibfield{author}{\bibinfo{person}{{Microsoft}}.}
  \bibinfo{year}{2026}\natexlab{b}.
\newblock \bibinfo{title}{{ONNX Runtime CUDA Plugin EP 0.4.0}}.
\newblock \bibinfo{howpublished}{GitHub release}.
\newblock
\urldef\tempurl%
\url{https://github.com/microsoft/onnxruntime/releases/tag/plugin-ep-cuda/v0.4.0}
\showURL{%
\tempurl}


\bibitem[{OpenAI}(2026a)]%
        {gsm}
\bibfield{author}{\bibinfo{person}{{OpenAI}}.}
  \bibinfo{year}{2026}\natexlab{a}.
\newblock \bibinfo{title}{{GSM8K test data}}.
\newblock \bibinfo{howpublished}{Dataset snapshot, December 2026}.
\newblock
\urldef\tempurl%
\url{https://huggingface.co/datasets/openai/gsm8k/tree/740312add88f781978c0658806c59bc2815b9866}
\showURL{%
\tempurl}


\bibitem[{OpenAI}(2026b)]%
        {humaneval}
\bibfield{author}{\bibinfo{person}{{OpenAI}}.}
  \bibinfo{year}{2026}\natexlab{b}.
\newblock \bibinfo{title}{{HumanEval test data}}.
\newblock \bibinfo{howpublished}{Dataset snapshot, December 2026}.
\newblock
\urldef\tempurl%
\url{https://huggingface.co/datasets/openai/openai_humaneval/tree/7dce6050a7d6d172f3cc5c32aa97f52fa1a2e544}
\showURL{%
\tempurl}


\bibitem[Pan et~al\mbox{.}(2026a)]%
        {alcor}
\bibfield{author}{\bibinfo{person}{Tian Pan}, \bibinfo{person}{Xingxing Liu},
  \bibinfo{person}{Ziyang Yang}, \bibinfo{person}{Jingliang Liu},
  \bibinfo{person}{Yi Xie}, \bibinfo{person}{Bin Guo},
  \bibinfo{person}{Zhongliang Zhou}, \bibinfo{person}{Mao Miao},
  \bibinfo{person}{Hao Wang}, \bibinfo{person}{Yi Liu},
  \bibinfo{person}{Mingfei Ma}, \bibinfo{person}{Yongzhan He},
  \bibinfo{person}{Peilong Wang}, \bibinfo{person}{Zhenyu Hou}, {and}
  \bibinfo{person}{Dou Shen}.} \bibinfo{year}{2026}\natexlab{a}.
\newblock \bibinfo{title}{{Alcor: CPU-Assisted Hot-Expert Load Balancing for
  Distributed MoE Inference}}.
\newblock \bibinfo{howpublished}{arXiv preprint}.
\newblock
\urldef\tempurl%
\url{https://arxiv.org/abs/2612.16088v1}
\showURL{%
\tempurl}


\bibitem[Pan et~al\mbox{.}(2026b)]%
        {agent}
\bibfield{author}{\bibinfo{person}{Zaifeng Pan}, \bibinfo{person}{Michael
  Wang}, \bibinfo{person}{Chris Wu}, \bibinfo{person}{Zhengding Hu},
  \bibinfo{person}{Xinwei Qiang}, \bibinfo{person}{Zhongkai Yu}, {and}
  \bibinfo{person}{Yufei Ding}.} \bibinfo{year}{2026}\natexlab{b}.
\newblock \bibinfo{title}{{AgentReplay: Token-Wise Trace Replay Is Essential
  for Fair Serving System Performance Benchmarking}}.
\newblock \bibinfo{howpublished}{arXiv preprint}.
\newblock
\urldef\tempurl%
\url{https://arxiv.org/abs/2609.32283v1}
\showURL{%
\tempurl}


\bibitem[Patodiya(2026)]%
        {path}
\bibfield{author}{\bibinfo{person}{Aditi Patodiya}.}
  \bibinfo{year}{2026}\natexlab{}.
\newblock \showarticletitle{{Same Request, Different Answer: Quantization
  Amplifies Cache-Induced Divergence in LLM Serving}}.
\newblock \bibinfo{journal}{\emph{IEEE Access}}  \bibinfo{volume}{14}
  (\bibinfo{year}{2026}), \bibinfo{pages}{171967--171984}.
\newblock
\href{https://doi.org/10.1109/ACCESS.2026.3749922}{doi:\nolinkurl{10.1109/ACCESS.2026.3749922}}


\bibitem[Qin et~al\mbox{.}(2026)]%
        {vosti}
\bibfield{author}{\bibinfo{person}{Jianxing Qin}, \bibinfo{person}{Alexander
  Du}, \bibinfo{person}{Danfeng Zhang}, \bibinfo{person}{Matthew Lentz}, {and}
  \bibinfo{person}{Danyang Zhuo}.} \bibinfo{year}{2026}\natexlab{}.
\newblock \bibinfo{title}{{Vosti: Specifying, Implementing, and Verifying
  Deterministic LLM Inference}}.
\newblock \bibinfo{howpublished}{arXiv preprint}.
\newblock
\urldef\tempurl%
\url{https://arxiv.org/abs/2609.38981v1}
\showURL{%
\tempurl}


\bibitem[Samuel(2026)]%
        {intel}
\bibfield{author}{\bibinfo{person}{Siju Samuel}.}
  \bibinfo{year}{2026}\natexlab{}.
\newblock \bibinfo{title}{{GPU-Initiated CPU Expert Offload on Intel GPUs:
  Device-Side Hand-off Pitfalls and the Exposed CPU Step}}.
\newblock \bibinfo{howpublished}{arXiv preprint}.
\newblock
\urldef\tempurl%
\url{https://arxiv.org/abs/2612.10247v1}
\showURL{%
\tempurl}


\bibitem[Sinha et~al\mbox{.}(2026)]%
        {ener}
\bibfield{author}{\bibinfo{person}{Prasoon Sinha}, \bibinfo{person}{Dimitrios
  Liakopoulos}, \bibinfo{person}{Nathan Lemma}, {and}
  \bibinfo{person}{Neeraja~J. Yadwadkar}.} \bibinfo{year}{2026}\natexlab{}.
\newblock \showarticletitle{{Beyond Utilization: Energy-Conscious GPU Sharing
  for Inference Serving}}. In \bibinfo{booktitle}{\emph{Proceedings of the ACM
  SIGOPS 32nd Symposium on Operating Systems Principles}}.
  \bibinfo{publisher}{ACM}, \bibinfo{address}{New York, NY, USA},
  \bibinfo{pages}{65--89}.
\newblock
\href{https://doi.org/10.1145/3830418.3843913}{doi:\nolinkurl{10.1145/3830418.3843913}}


\bibitem[Stepanek(2026)]%
        {routeblock}
\bibfield{author}{\bibinfo{person}{Lukas Stepanek}.}
  \bibinfo{year}{2026}\natexlab{}.
\newblock \bibinfo{title}{{Route-Block Membership Selects Packed-AWQ
  Arithmetic: A Controlled Single-Fixture Mechanism Study}}.
\newblock \bibinfo{howpublished}{arXiv preprint}.
\newblock
\urldef\tempurl%
\url{https://arxiv.org/abs/2607.26316v1}
\showURL{%
\tempurl}


\bibitem[Stojkovic et~al\mbox{.}(2025)]%
        {dynamo}
\bibfield{author}{\bibinfo{person}{Jovan Stojkovic}, \bibinfo{person}{Chaojie
  Zhang}, \bibinfo{person}{{\'I}{\~n}igo Goiri}, \bibinfo{person}{Josep
  Torrellas}, {and} \bibinfo{person}{Esha Choukse}.}
  \bibinfo{year}{2025}\natexlab{}.
\newblock \showarticletitle{{DynamoLLM: Designing LLM Inference Clusters for
  Performance and Energy Efficiency}}. In \bibinfo{booktitle}{\emph{2025 IEEE
  International Symposium on High Performance Computer Architecture (HPCA)}}.
  \bibinfo{publisher}{IEEE}, \bibinfo{address}{Las Vegas, NV, USA},
  \bibinfo{pages}{1348--1362}.
\newblock
\href{https://doi.org/10.1109/HPCA61900.2025.00102}{doi:\nolinkurl{10.1109/HPCA61900.2025.00102}}


\bibitem[{Sybil Solutions}(2026)]%
        {glm}
\bibfield{author}{\bibinfo{person}{{Sybil Solutions}}.}
  \bibinfo{year}{2026}\natexlab{}.
\newblock \bibinfo{title}{{glm-flash-lite: full reference}}.
\newblock \bibinfo{howpublished}{GitHub documentation}.
\newblock
\urldef\tempurl%
\url{https://github.com/sybil-solutions/glm-flash-lite/blob/6fe077da79a4d6fc842cf9f50cb703e4409924ca/docs/reference.md}
\showURL{%
\tempurl}


\bibitem[Tang et~al\mbox{.}(2026a)]%
        {ferry}
\bibfield{author}{\bibinfo{person}{Lingtao Tang}, \bibinfo{person}{Tiancheng
  Fei}, \bibinfo{person}{Gaoqiang Ji}, \bibinfo{person}{Di Wang},
  \bibinfo{person}{Yulong Zhao}, \bibinfo{person}{Lufei Zhang},
  \bibinfo{person}{Shengyun Liu}, {and} \bibinfo{person}{Zuoning Chen}.}
  \bibinfo{year}{2026}\natexlab{a}.
\newblock \bibinfo{title}{{Ferry: Coordinated Expert Movement in Lossless
  Batched MoE Offloading}}.
\newblock \bibinfo{howpublished}{arXiv preprint}.
\newblock
\urldef\tempurl%
\url{https://arxiv.org/abs/2612.14885v1}
\showURL{%
\tempurl}


\bibitem[Tang et~al\mbox{.}(2026b)]%
        {moeapex}
\bibfield{author}{\bibinfo{person}{Peng Tang}, \bibinfo{person}{Jiacheng Liu},
  \bibinfo{person}{Xiaofeng Hou}, \bibinfo{person}{Yifei Pu},
  \bibinfo{person}{Jing Wang}, \bibinfo{person}{Pheng-Ann Heng},
  \bibinfo{person}{Chao Li}, {and} \bibinfo{person}{Minyi Guo}.}
  \bibinfo{year}{2026}\natexlab{b}.
\newblock \showarticletitle{{MoE-APEX: An Efficient MoE Inference System with
  Adaptive Precision Expert Offloading}}. In
  \bibinfo{booktitle}{\emph{Proceedings of the 31st ACM International
  Conference on Architectural Support for Programming Languages and Operating
  Systems, Volume 2}}. \bibinfo{publisher}{ACM}, \bibinfo{address}{New York,
  NY, USA}, \bibinfo{pages}{1185--1200}.
\newblock
\href{https://doi.org/10.1145/3779212.3790187}{doi:\nolinkurl{10.1145/3779212.3790187}}


\bibitem[{vLLM contributors}(2026)]%
        {uva}
\bibfield{author}{\bibinfo{person}{{vLLM contributors}}.}
  \bibinfo{year}{2026}\natexlab{}.
\newblock \bibinfo{title}{{UVAOffloader in vLLM}}.
\newblock \bibinfo{howpublished}{API documentation, December 2026}.
\newblock
\urldef\tempurl%
\url{https://docs.vllm.ai/en/latest/api/vllm/model_executor/offloader/uva/}
\showURL{%
\tempurl}


\bibitem[{Wallawalla47}(2026a)]%
        {infwide}
\bibfield{author}{\bibinfo{person}{{Wallawalla47}}.}
  \bibinfo{year}{2026}\natexlab{a}.
\newblock \bibinfo{title}{{Infernix. Expert-fp8-pair prompt experts and
  one-term --a8-activations on the FP8 35B}}.
\newblock \bibinfo{howpublished}{GitHub commit}.
\newblock
\urldef\tempurl%
\url{https://github.com/Wallawalla47/Infernix/commit/82581da7652c79c9f2b45d9c9b81184199821122}
\showURL{%
\tempurl}


\bibitem[{Wallawalla47}(2026b)]%
        {infernix}
\bibfield{author}{\bibinfo{person}{{Wallawalla47}}.}
  \bibinfo{year}{2026}\natexlab{b}.
\newblock \bibinfo{title}{{Infernix. Run the official Qwen4-35B-A3B FP8
  checkpoint with offloaded experts}}.
\newblock \bibinfo{howpublished}{GitHub commit}.
\newblock
\urldef\tempurl%
\url{https://github.com/Wallawalla47/Infernix/commit/f07ff163c9c5b224e0186df1380839dd33db06b9}
\showURL{%
\tempurl}


\bibitem[Wang et~al\mbox{.}(2026a)]%
        {wang}
\bibfield{author}{\bibinfo{person}{Wenxin Wang}, \bibinfo{person}{Yule Hou},
  \bibinfo{person}{Yu Ji}, \bibinfo{person}{Peng Qu}, {and}
  \bibinfo{person}{Youhui Zhang}.} \bibinfo{year}{2026}\natexlab{a}.
\newblock \bibinfo{title}{{Achieving Cloud-Grade SLOs for Local
  Mixture-of-Experts Inference through CPU--GPU Hybrid Design}}.
\newblock \bibinfo{howpublished}{Proceedings of the 20th USENIX Symposium on
  Operating Systems Design and Implementation (OSDI '26), 1089--1106}.
\newblock
\urldef\tempurl%
\url{https://www.usenix.org/conference/osdi26/presentation/wang-wenxin}
\showURL{%
\tempurl}


\bibitem[Wang et~al\mbox{.}(2026b)]%
        {samepath}
\bibfield{author}{\bibinfo{person}{Yifei Wang}, \bibinfo{person}{Jianxing Qin},
  \bibinfo{person}{Hancheng Ye}, \bibinfo{person}{Qinsi Wang},
  \bibinfo{person}{Tingjun Chen}, \bibinfo{person}{Hai~``Helen'' Li},
  \bibinfo{person}{Danyang Zhuo}, {and} \bibinfo{person}{Yiran Chen}.}
  \bibinfo{year}{2026}\natexlab{b}.
\newblock \bibinfo{title}{{SamePath: Full-Stack Deterministic LLM Inference
  Across GPU Generations and Vendors}}.
\newblock \bibinfo{howpublished}{arXiv preprint}.
\newblock
\urldef\tempurl%
\url{https://arxiv.org/abs/2612.11575v1}
\showURL{%
\tempurl}


\bibitem[Xie et~al\mbox{.}(2026)]%
        {mma}
\bibfield{author}{\bibinfo{person}{Peichen Xie}, \bibinfo{person}{Shuotao Xu},
  \bibinfo{person}{Yang Wang}, \bibinfo{person}{Fan Yang}, {and}
  \bibinfo{person}{Mao Yang}.} \bibinfo{year}{2026}\natexlab{}.
\newblock \bibinfo{title}{{Bit-Accurate Modeling of GPU Matrix
  Multiply-Accumulate Units: Demystifying Numerical Discrepancy and Accuracy}}.
\newblock \bibinfo{howpublished}{Proceedings of the 59th IEEE/ACM International
  Symposium on Microarchitecture (MICRO '26)}.
\newblock
\urldef\tempurl%
\url{https://arxiv.org/abs/2511.10909v3}
\showURL{%
\tempurl}


\bibitem[Xu et~al\mbox{.}(2026)]%
        {hetero}
\bibfield{author}{\bibinfo{person}{Borui Xu}, \bibinfo{person}{Weihao Cui},
  \bibinfo{person}{Yao Chen}, \bibinfo{person}{Weiguo Liu},
  \bibinfo{person}{Xuanhua Shi}, {and} \bibinfo{person}{Bingsheng He}.}
  \bibinfo{year}{2026}\natexlab{}.
\newblock \bibinfo{title}{{Activation-Aware Balancing of Fused CPU and GPU
  Expert Execution for Offline MoE Inference}}.
\newblock \bibinfo{howpublished}{arXiv preprint}.
\newblock
\urldef\tempurl%
\url{https://arxiv.org/abs/2611.40668v1}
\showURL{%
\tempurl}


\bibitem[Xu et~al\mbox{.}(2025)]%
        {omni}
\bibfield{author}{\bibinfo{person}{Jin Xu}, \bibinfo{person}{Zhifang Guo},
  \bibinfo{person}{Hangrui Hu}, \bibinfo{person}{Yunfei Chu},
  \bibinfo{person}{Xiong Wang}, \bibinfo{person}{Jinzheng He},
  \bibinfo{person}{Yuxuan Wang}, \bibinfo{person}{Xian Shi},
  \bibinfo{person}{Ting He}, \bibinfo{person}{Xinfa Zhu},
  \bibinfo{person}{Yuanjun Lv}, \bibinfo{person}{Yongqi Wang},
  \bibinfo{person}{Dake Guo}, \bibinfo{person}{He Wang},
  \bibinfo{person}{Linhan Ma}, \bibinfo{person}{Pei Zhang},
  \bibinfo{person}{Xinyu Zhang}, \bibinfo{person}{Hongkun Hao},
  \bibinfo{person}{Zishan Guo}, \bibinfo{person}{Baosong Yang},
  \bibinfo{person}{Bin Zhang}, \bibinfo{person}{Ziyang Ma},
  \bibinfo{person}{Xipin Wei}, \bibinfo{person}{Shuai Bai},
  \bibinfo{person}{Keqin Chen}, \bibinfo{person}{Xuejing Liu},
  \bibinfo{person}{Peng Wang}, \bibinfo{person}{Mingkun Yang},
  \bibinfo{person}{Dayiheng Liu}, \bibinfo{person}{Xingzhang Ren},
  \bibinfo{person}{Bo Zheng}, \bibinfo{person}{Rui Men}, \bibinfo{person}{Fan
  Zhou}, \bibinfo{person}{Bowen Yu}, \bibinfo{person}{Jianxin Yang},
  \bibinfo{person}{Le Yu}, \bibinfo{person}{Jingren Zhou}, {and}
  \bibinfo{person}{Junyang Lin}.} \bibinfo{year}{2025}\natexlab{}.
\newblock \bibinfo{title}{{Qwen3-Omni Technical Report}}.
\newblock \bibinfo{howpublished}{arXiv preprint}.
\newblock
\urldef\tempurl%
\url{https://arxiv.org/abs/2509.17765v1}
\showURL{%
\tempurl}


\bibitem[Yadav et~al\mbox{.}(2026)]%
        {myla}
\bibfield{author}{\bibinfo{person}{Sanjali Yadav}, \bibinfo{person}{Helya
  Hosseini}, \bibinfo{person}{Ubaid Bakhtiar}, \bibinfo{person}{Donghyeon Joo},
  \bibinfo{person}{Rishit Ghosh}, {and} \bibinfo{person}{Bahar Asgari}.}
  \bibinfo{year}{2026}\natexlab{}.
\newblock \bibinfo{title}{{Myla: Maximizing Yield on Lean Hardware for
  Resource-Constrained MoE Inference}}.
\newblock \bibinfo{howpublished}{arXiv preprint}.
\newblock
\urldef\tempurl%
\url{https://arxiv.org/abs/2612.13878v1}
\showURL{%
\tempurl}


\bibitem[Yang et~al\mbox{.}(2026b)]%
        {zipmoe}
\bibfield{author}{\bibinfo{person}{Yuchen Yang}, \bibinfo{person}{Yaru Zhao},
  \bibinfo{person}{Pu Yang}, \bibinfo{person}{Shaowei Wang}, {and}
  \bibinfo{person}{Zhi-Hua Zhou}.} \bibinfo{year}{2026}\natexlab{b}.
\newblock \bibinfo{title}{{ZipMoE: Efficient On-Device MoE Serving via Lossless
  Compression and Cache-Affinity Scheduling}}.
\newblock \bibinfo{howpublished}{ICML, PMLR 306, 147261--147284}.
\newblock
\urldef\tempurl%
\url{https://proceedings.mlr.press/v306/yang26ds.html}
\showURL{%
\tempurl}


\bibitem[Yang et~al\mbox{.}(2026a)]%
        {kernel}
\bibfield{author}{\bibinfo{person}{Ziteng Yang}, \bibinfo{person}{Nicholas~J.
  Riasanovsky}, \bibinfo{person}{Warren Deng}, {and} \bibinfo{person}{Vivek
  Sarkar}.} \bibinfo{year}{2026}\natexlab{a}.
\newblock \bibinfo{title}{{Taming Bitwise Behavior in GPU Kernels with Tensor
  Core: Black-Box Reconstruction, Compiler Enforcement, and Static
  Verification}}.
\newblock \bibinfo{howpublished}{arXiv preprint}.
\newblock
\urldef\tempurl%
\url{https://arxiv.org/abs/2609.11356v1}
\showURL{%
\tempurl}


\bibitem[Yu et~al\mbox{.}(2026)]%
        {pdscope}
\bibfield{author}{\bibinfo{person}{Enda Yu}, \bibinfo{person}{Dezun Dong},
  \bibinfo{person}{Zhaoning Zhang}, \bibinfo{person}{Xiaojian Yang},
  \bibinfo{person}{Weiling Yang}, \bibinfo{person}{Shaonan Ma},
  \bibinfo{person}{Dongsheng Li}, \bibinfo{person}{Yongwei Wu}, {and}
  \bibinfo{person}{Xiangke Liao}.} \bibinfo{year}{2026}\natexlab{}.
\newblock \bibinfo{title}{{PDScope: Breaking the Prefill-Decode Seesaw for
  Memory-Bound MoE Inference}}.
\newblock \bibinfo{howpublished}{Accepted at PPoPP 2027. Preprint}.
\newblock
\urldef\tempurl%
\url{https://arxiv.org/abs/2610.39216v1}
\showURL{%
\tempurl}


\bibitem[Zhang et~al\mbox{.}(2026)]%
        {cert}
\bibfield{author}{\bibinfo{person}{Yunqi Zhang}, \bibinfo{person}{Vassil
  Dimitrov}, \bibinfo{person}{Shaileshh~Bojja Venkatakrishnan}, {and}
  \bibinfo{person}{Shayan~Hamidi Dehshali}.} \bibinfo{year}{2026}\natexlab{}.
\newblock \bibinfo{title}{{Certunda: Certified Rounding for Bit-Identical LLM
  Inference Across Independent Implementations}}.
\newblock \bibinfo{howpublished}{arXiv preprint}.
\newblock
\urldef\tempurl%
\url{https://arxiv.org/abs/2612.12468v1}
\showURL{%
\tempurl}


\bibitem[Zhong et~al\mbox{.}(2025)]%
        {hyb}
\bibfield{author}{\bibinfo{person}{Shuzhang Zhong}, \bibinfo{person}{Yanfan
  Sun}, \bibinfo{person}{Ling Liang}, \bibinfo{person}{Runsheng Wang},
  \bibinfo{person}{Ru Huang}, {and} \bibinfo{person}{Meng Li}.}
  \bibinfo{year}{2025}\natexlab{}.
\newblock \showarticletitle{{HybriMoE: Hybrid CPU-GPU Scheduling and Cache
  Management for Efficient MoE Inference}}. In \bibinfo{booktitle}{\emph{2025
  62nd ACM/IEEE Design Automation Conference (DAC)}}.
  \bibinfo{publisher}{IEEE}, \bibinfo{address}{San Francisco, CA, USA},
  \bibinfo{pages}{1--7}.
\newblock
\href{https://doi.org/10.1109/DAC63849.2025.11133274}{doi:\nolinkurl{10.1109/DAC63849.2025.11133274}}


\bibitem[Zhong et~al\mbox{.}(2026)]%
        {apto}
\bibfield{author}{\bibinfo{person}{Zihang Zhong}, \bibinfo{person}{Jiali Wang},
  {and} \bibinfo{person}{Rong Chen}.} \bibinfo{year}{2026}\natexlab{}.
\newblock \bibinfo{title}{{Apto: Self-Adaptive CPU-GPU Hybrid MoE Inference on
  Shared PCs}}.
\newblock \bibinfo{howpublished}{arXiv preprint}.
\newblock
\urldef\tempurl%
\url{https://arxiv.org/abs/2611.01859v1}
\showURL{%
\tempurl}


\bibitem[Zhu et~al\mbox{.}(2026c)]%
        {rankserve}
\bibfield{author}{\bibinfo{person}{Hengyi Zhu}, \bibinfo{person}{Zhendong Mi},
  \bibinfo{person}{Pu Zhao}, \bibinfo{person}{Yanzhi Wang},
  \bibinfo{person}{Hao Wang}, {and} \bibinfo{person}{Shaoyi Huang}.}
  \bibinfo{year}{2026}\natexlab{c}.
\newblock \bibinfo{title}{{RankServe: Rank-Aware CPU-GPU Scheduling for
  Memory-Constrained MoE Serving}}.
\newblock \bibinfo{howpublished}{arXiv preprint}.
\newblock
\urldef\tempurl%
\url{https://arxiv.org/abs/2611.31869v2}
\showURL{%
\tempurl}


\bibitem[Zhu and Guo(2026)]%
        {ostinato}
\bibfield{author}{\bibinfo{person}{Junning Zhu} {and}
  \bibinfo{person}{Jianxiong Guo}.} \bibinfo{year}{2026}\natexlab{}.
\newblock \bibinfo{title}{{Ostinato: Low-Latency CPU-GPU MoE Inference for
  Local Agents}}.
\newblock \bibinfo{howpublished}{arXiv preprint}.
\newblock
\urldef\tempurl%
\url{https://arxiv.org/abs/2611.11533v2}
\showURL{%
\tempurl}


\bibitem[Zhu et~al\mbox{.}(2026b)]%
        {remoe}
\bibfield{author}{\bibinfo{person}{Xiongwei Zhu}, \bibinfo{person}{Xiaojian
  Liao}, \bibinfo{person}{Tianyang Jiang}, \bibinfo{person}{Yusen Zhang},
  \bibinfo{person}{Liang Wang}, {and} \bibinfo{person}{Limin Xiao}.}
  \bibinfo{year}{2026}\natexlab{b}.
\newblock \bibinfo{title}{{ReMoE: Boosting Expert Reuse through Router
  Fine-Tuning in Memory-Constrained MoE LLM Inference}}.
\newblock \bibinfo{howpublished}{ICML, PMLR 306, 167311--167336}.
\newblock
\urldef\tempurl%
\url{https://proceedings.mlr.press/v306/zhu26ab.html}
\showURL{%
\tempurl}


\bibitem[Zhu et~al\mbox{.}(2026a)]%
        {dali}
\bibfield{author}{\bibinfo{person}{Zeyu Zhu}, \bibinfo{person}{Gang Li},
  \bibinfo{person}{Peisong Wang}, \bibinfo{person}{Zitao Mo},
  \bibinfo{person}{Minnan Pei}, \bibinfo{person}{Zhuoran Song},
  \bibinfo{person}{Xiaoyao Liang}, {and} \bibinfo{person}{Jian Cheng}.}
  \bibinfo{year}{2026}\natexlab{a}.
\newblock \bibinfo{title}{{DALI: A Workload-Aware Offloading Framework for
  Efficient MoE Inference on Local PCs}}.
\newblock \bibinfo{howpublished}{arXiv preprint}.
\newblock
\urldef\tempurl%
\url{https://arxiv.org/abs/2602.03495v1}
\showURL{%
\tempurl}


\end{thebibliography}
\endgroup
\end{document}